\documentclass[aps,preprint,amsmath,amssymb]{revtex4-2}
\makeatletter
\def\frontmatter@preabstractspace{45pt}
\makeatother

\usepackage{braket}
\usepackage{graphicx,xcolor}
\usepackage[colorlinks=true]{hyperref}

\newcommand{\dd}{\mathop{}\!\mathrm{d}}
\DeclareMathOperator{\Tr}{Tr}
\newcommand{\Order}{\mathcal{O}}

\newcommand{\nvec}{\mathbf{n}}
\newcommand{\pvec}{\mathbf{p}}
\newcommand{\qvec}{\mathbf{q}}
\newcommand{\MphD}{{\phantom{\dagger}}}
\newcommand{\rhobar}{\bar{\rho}}

\newcommand{\Dim}{\mathcal{D}}
\newcommand{\Kernal}{\mathcal{K}}
\newcommand{\Lindblad}{\mathcal{L}}
\newcommand{\Record}{\mathcal{R}}

\begin{document}

\title{Microscopic quantum dynamics of\\ the monitored Bose-Hubbard model}

\author{Ziqi Zhou}
\email{ziqi.zhou@stonybrook.edu}
\affiliation{
    Department of Physics and Astronomy,
    Stony Brook University,
    Stony Brook, New York 11794, USA
}

\author{Pushkar Mohile}
\email{pushkar.mohile@stonybrook.edu}
\affiliation{
    Department of Physics and Astronomy,
    Stony Brook University,
    Stony Brook, New York 11794, USA
}

\author{Paul M.~Goldbart}
\email{paul.goldbart@stonybrook.edu}
\affiliation{
    Department of Physics and Astronomy,
    Stony Brook University,
    Stony Brook, New York 11794, USA
}

\date{\today}

\begin{abstract} 
We investigate the impact of random quantum measurements of on-site occupation numbers on the microscopic dynamics of the Bose–Hubbard model with fixed particle number, focusing on the long-time behavior.
By employing the quantum trajectory method with matrix product states, we survey the dynamics for one-dimensional lattices across a range of values of  hopping parameter and measurement rate.
We track the half-chain entanglement entropy as well as three related measures of the local occupation-number fluctuations: canonical (i.e., total), Edwards-Anderson (EA), and quantum variance. 
These quantities enable us to identify distinct regimes which characterize the ensemble of states that result from the randomness in the monitoring of the otherwise-unitarily evolving system. 
On tuning the measurement rate from lower to higher values, we find a crossover, from a hopping-dominated regime of high entanglement to a regime of low entanglement, and a corresponding redistribution of the total on-site number variance, between the EA and quantum types. 
Additionally, we find a pronounced enhancement of the amplitude of the one-body coherence within the crossover region, relative to its values in the more frequent and less frequent measurement regimes. 
We present explanations of these behaviors gleaned from the study of the microscopic dynamics of small subsystems.
The presence of appreciable entanglement entropy and number fluctuations even in the strongly interaction-dominated, infrequent-measurement regime, indicates a substantial departure from the Mott-insulating state. 
An accompanying analysis of this regime raises the possibility of complex mesoscale dynamics there. 
\end{abstract}

\maketitle
\newpage

\section{Introduction} 

Repeatedly measured quantum many-body systems exhibit a strikingly diverse landscape of phenomena~\cite{daley2014quantum,
mazzucchi2016quantum,hamazaki2026introduction,li2018quantum}, most clearly in monitored quantum circuits~\footnote{Such systems may also find application in important settings such as measurement-based quantum computing~\cite{RaussendorfBriegel2001,RaussendorfBrowneBriegel2003}, state preparation~\cite{Ippoliti2021,Piroli2021,SahayVerresen2024}, and quantum error correction~\cite{AhnDohertyLandahl2002,HastingsHaah2021,krinner2022realizing}.}.
In view of the richness of the landscape even of random quantum circuits (which typically have minimal structure, abstracted from some underlying microscopic realization), in this Paper we explore the impact of random measurements on systems governed by quantum Hamiltonians that are both nonrandom and structured. 
Of particular interest to us is to survey and catalog the extent to which competing terms in the Hamiltonian, which underlie ground-state quantum phase transitions, continue to influence the dynamics of systems when randomly monitored. 
At first sight, no such influence is present: on averaging over measurement records, the density matrix at long times settles into the maximally mixed state (appropriately constrained by any global conservation laws), which is as featureless as can be~\cite{pichler2010nonequilibrium,poletti2012interaction,fuji2020measurement,bonnes2014superoperators}. 
Hidden beneath such bland mixed states are, however, a rich set of phenomena and dynamical phases, found by considering diagnostics that are conditioned on the record of the measurements and their outcomes~\cite{fuji2020measurement,fisher2023random,hamazaki2026introduction}. 

The Bose-Hubbard model is a rich setting in which to undertake this survey, following~\cite{tang2020measurement,fuji2020measurement,martinvazquez2024phase}: it features a comprehensively-studied quantum phase transition in its ground state, in addition to well-understood dynamical phenomena, such as its response to quenching~\cite{strand2015nonequilibrium,kaufman2016quantum}. 
Measurement-induced phase transitions of the Bose-Hubbard system have also been investigated. 
They reveal, in addition to an entanglement transition~\cite{tang2020measurement,fuji2020measurement,martinvazquez2024phase}, a \lq\lq charge sharpening\rq\rq\ transition~\cite{agrawal2022entanglement,barratt2022field,chakraborty2024charge,tang2026meanfield}, through which one learns that at late times the global-$\mathrm{U(1)}$ conserved charge (in this case, the total particle number) becomes well defined, i.e., its variance drops to zero at long times (albeit with distinct time-scalings in different phases~\footnote{This transition is associated with a qualitative change in the time it takes to learn the total particle number via  measurements of local particle numbers: 
in the \lq\lq charge-sharp\rq\rq\ phase the sharpening time grows logarithmically with the system size; 
in the \lq\lq charge-fuzzy\rq\rq\ phase it grows as a power of the size.}). 

The simple question that has motivated us in the present work is this: 
at fixed total particle number, where the global charge is sharp, what do the particles on the lattice actually do? In particular, do any vestiges of superfluidity in the hopping-dominated phase survive even infrequent measurements? And does the low measurement region retain any information about the superfluid-to-insulator transition? 

Recall that the Bose-Hubbard model combines hopping, which favors particle delocalization and quantum phase coherence and thus promotes superfluidity~\cite{fisher1989boson,greiner2002quantum}, together with repulsive interactions, which suppress local number fluctuations~\cite{fisher1989boson,freericks1995strong,sengupta2005mott,teichmann2009bose} and thus promote incompressibility. 
The associated frustration underlies the textbook superfluid-to-Mott-insulator transition exhibited by this model~\cite{fisher1989boson,greiner2002quantum,kuehner2000one,rancon2013quantum}.

Our focus in the present Paper is on the interplay between the aforementioned dynamics and measurements of the local occupation number made on random sites of the lattice at Poisson-random times characterized by a fixed rate $\lambda$. 
These measurements favor sharp \textit{local} occupation numbers in quantum trajectories~\cite{daley2014quantum,fuji2020measurement,tang2026meanfield}. 
Because they disrupt coherence between the measured site and the remainder of the system, they tend to suppress superfluidity and promote insulation.
Our analysis is centered on systems that are (spatially) one-dimensional. 
In the absence of measurements, and at integer fillings (i.e., particles per lattice site), 
the ground-state (quasi-long-rang ordered) superfluid-to-Mott insulator transition lies in Berezinskii-Kosterlitz-Thouless universality class~\cite{kuehner2000one}.

We note that conventional order parameters that distinguish phases in the ground-state transition are uninformative in the measured setting.
This is because, as mentioned above, averaging of the density matrix over the measurements and outcomes can obscure distinctions between dynamical phases~\cite{fisher2023random,friedman2023measurement,hamazaki2026introduction}. 
The disambiguation of these phases can be accomplished by means of the trajectory description of the ensemble of states. 
This is because quantities nonlinear in the density matrix (such as the entanglement and R\'enyi entropies) that are conditioned on the measurement records may exhibit qualitatively distinct behavior in their transient and/or long-term dynamics in various dynamical phases~\cite{garrahan2010thermodynamics,tang2020measurement,altland2022dynamics,hamazaki2026introduction}.
In order to characterize various distinct phases that monitored systems can exhibit, a range of diagnostics have been constructed and employed: 
(i)~information-theoretic measures, such as trajectory-dependent entanglement entropy~\cite{tang2020measurement,fuji2020measurement,goto2020measurement,martinvazquez2024phase} and mutual information~\cite{fuji2020measurement,zabalo2020critical}; and 
(ii)~particle-number fluctuation measures~\cite{fuji2020measurement,oshima2023charge}.
Expounding further, the trajectory-dependent entanglement entropy is widely used to diagnose dynamical phase transitions in monitored open quantum systems~\cite{li2018quantum,chan2019unitary,skinner2019measurement,altland2022dynamics,fisher2023random} 
that feature transitions between volume-law ($S_A$ proportional to the volume of region $A$) and area-law ($S_A$ proportional to the size of boundary of region $A$, e.g. constant in one dimension) entanglement behavior~\cite{li2018quantum,chan2019unitary,skinner2019measurement}. 
This change in entanglement behavior is tied to the scrambling and propagation of quantum information across the monitored system~\cite{nahum2017quantum,choi2020quantum,gullans2020dynamical,gullans2020scalable}.
This change in behavior has been investigated via theoretical models involving minimum-cut constructions and replica statistical-mechanics that furnish geometric interpretations of these transitions, with exact percolation descriptions arising in specific limits~\cite{skinner2019measurement,jian2020measurement,bao2020theory}.  

\begin{figure}[tbp]
    \centering
    \includegraphics[width=0.5\columnwidth]{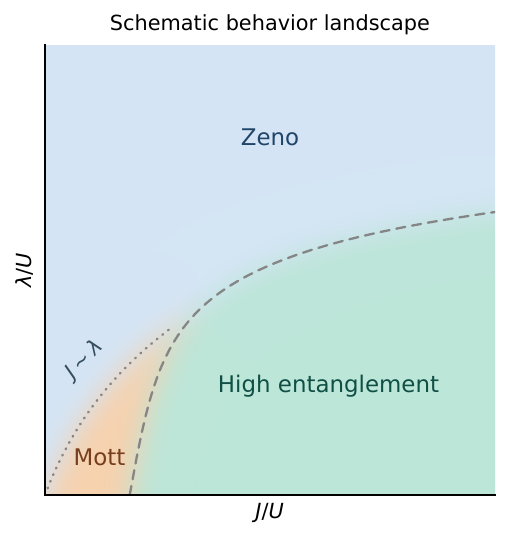}
    \caption{
    Schematic description of the various regimes of the monitored Bose-Hubbard model with varying values of the hopping strength $J$ and the measurement rate $\lambda$, in units of the on-site interaction strength $U$.
    }
    \label{fig:regime_sketch}
\end{figure}

Numerical simulation methods have played an important role in evaluating the diagnostics that characterize the various phases of monitored quantum systems~\cite{zabalo2020critical,lunt2021measurement,zabalo2022operator}. 
For addressing the dynamics of Bose-Hubbard systems 
under various monitoring protocols, MPS-based quantum trajectory methods have proven effective in capturing quantum evolution, even in the presence of coupling to an environment~\cite{bonnes2014superoperators,daley2014quantum,jaschke2019one,sander2025large}. 
However, because representing volume-law-entangled states generally requires an MPS bond dimension that grows exponentially with subsystem size, MPS-based methods are of limited effectiveness in describing volume-law entangled phases~\cite{bonnes2014superoperators,jaschke2019one}. 
Nevertheless, even when the entanglement of the underlying states exceeds the capacity of the bond dimension employed, the resulting MPS states are indicative of a high-entanglement regime. 
Highly entangled regimes can be accurately captured numerically via exact diagonalization methods, although these are of course limited to 
smaller systems ~\cite{jaschke2019one}.
As we shall describe in detail in the remainder of this Paper, we have undertaken an extensive survey of the measured one-dimensional Bose-Hubbard system, 
focusing on the interplay between inter-site hopping, on-site repulsion, and the rate of local particle number measurements. 
We accomplish this via MPS quantum trajectory methods, complemented by analyses of microscopic dynamics in smaller systems. 
The MPS approach reveals distinct regimes of many-particle behavior, separated by the behavior of both their entanglement entropy and their local number-fluctuations. 
We have studied two limiting cases of these regimes analytically: the Zeno (or large measurement-rate) limit and the fully scrambled (or high-entanglement) limit as well as the neighborhood of the Zeno limit. 
Moreover, for hopping much smaller than on-site interactions, and for measurement rates that are smaller still, the system permits the development of local number-fluctuations and entanglement, despite the na\"ive expectation of their suppression due to the large on-site repulsion. 
It occurs in what we shall call the Mott regime of parameters. 
A schematic sketch of these regimes can be found in Fig.~\ref{fig:regime_sketch}.
To obtain a more complete understanding of the regimes, we have have studied the underlying particle dynamics via exact diagonalization and perturbative analytical schemes. 
Through this analysis, and by making contact with previous results on quantum quenches of the unitary Bose-Hubbard model~\cite{cramer2008exact,strand2015nonequilibrium,kaufman2016quantum,calabrese2016quantum}, we have arrived at a picture of the  microscopic mechanism responsible for the distinct behavior in the regimes revealed by the MPS approach. 
As the monitored system evolves, we examine how the local time-scale of quantum scrambling and number fluctuation formation influence entanglement growth~\cite{yang2018entanglement,cresswell2018universal,choi2020quantum,jonay2018coarse,zhou2020entanglement,fan2026destruction}. 

We conclude these introductory remarks by noting that the model system considered here, as well as related monitoring processes, continue be stimulating arenas for the experimental exploration of many-body quantum dynamics. 
Example settings include cold-atom experiments, which have demonstrated measurement-induced suppression of tunneling in optical lattices~\cite{patil2015measurement} and have directly measured entanglement during unitary Bose-Hubbard evolution~\cite{islam2015measuring,kaufman2016quantum}. 
Complementary experiments in trapped-ion and superconducting-qubit circuits have probed measurement-induced quantum phases using purification and entanglement diagnostics~\cite{noel2022measurement,koh2023measurement}.

This Paper is organized as follows. 
In Sec.~\ref{sec: the model} we introduce the model and measurement protocol and derive analytical benchmarks for limiting cases. 
In addition, we connect quantum entanglement observations with monitored quantum circuit models~\cite{fisher2023random,potter2022entanglement,skinner2023lectures}.
In Sec.~\ref{section: quantum trajectories}, we present quantum trajectory simulation results on entanglement, local number fluctuations and quantum coherence, and identify a crossover in the parameter space between distinct regimes of of behavior.
In Sec.~\ref{section: recovery}, we examine how local quantum recovery may provide the microscopic explanation of the various behaviors found via our quantum trajectory simulations. 
In Sec.~\ref{sec: Concluding}, Concluding Remarks, we integrate the aforementioned results so as to provide a comprehensive view of the landscape of the system throughout the parameter space, together with the underlying mechanisms that give rise to it. 

\section{The model and its diagnostics}
\label{sec: the model}

We consider a soft-core Bose-Hubbard system on a discrete lattice having $L$ sites, evolving unitarily, punctuated by random measurements.   
The unitary evolution is governed by the Hamiltonian~\cite{fisher1989boson}
\begin{subequations}
\label{eq: BH Hamiltonian}
\begin{align}
    H_{\phantom{U}} &= H_J + H_U\,, \\
    H_J &= -J\sum_{(x,y)\,\in\,\mathrm{n.\,n.}} \left(b_x^\dagger b_y^{\MphD} + 
    b_y^\dagger b_x^{\MphD}\right)\,,\\
    H_U &= \frac{U}{2} \sum_{x\in L} n_x(n_x-1)\,,
\end{align}
\end{subequations}
where $\mathrm{n.\,n.}$ stands for nearest neighbors and for now we leave the particular lattice geometry (including its spatial dimension) unspecified. 
The Hamiltonian $H$ comprises a hopping term $H_J$ and an on-site repulsion term $H_U$. Each site can host arbitrarily many particles, $b_x$ and $b_x^\dagger$ denote the annihilation and creation operators on  site $x$, and $n_x=b_x^\dagger b_x^{\MphD}$ is the local number operator. Total particle number conservation allows the Fock space to be decomposed into fixed particle-number sectors, and we denote the average occupation per site for the total particle number $N$ by $\nu=N/L$. In a fixed total particle-number sector with $N$ particles, the Hilbert space dimension $\Dim_{N,L}$ is given by
\begin{equation}
    \Dim_{N,L} = \binom{N+L-1}{N}\,.
    \label{eq:HilbertSD}
\end{equation}

Next, we describe the measurement protocol. 
Each lattice site is associated with an independent Poisson process of local number-measurement events 
with measurement rate $\lambda$, which is held constant across the sites. At each measurement event, the local occupation number $n_x$ is measured projectively, with the outcome $o_x$. 
The Born rule governs the quantum-mechanical probability of these outcomes. 
We define projectors
\begin{equation}
    \Pi_{x,o}=\ket{o}\bra{o}_x\otimes I_{\bar x}\,,
\end{equation}
where $I_{\bar x}$ denotes the identity operator on the complement of site $x$.
These projectors form the complete set of orthogonal local number-projectors for site $x$.
Immediately after a local number-measurement at site $x$ with outcome $o_x\,$, the resulting state lies in a subspace of dimension $\Dim_{N-o_x,L-1}$.
We write the entire measurement record as the collection
\begin{equation}
    \Record \equiv 
    \{(t_1, x_1, o_1),(t_2, x_2, o_2),\ldots\}\,,
\end{equation}
where $t_e$, $x_e$ and $o_e$ are the time, site and outcome of measurement event $e$, respectively, and the label $e$ runs over all measurement events in the record under consideration.

Throughout this Paper our focus is on quantities that are averaged over measurement records, and we use the Born-rule weighting to undertake such averaging. 
We differentiate between measurement-record averages of quantities that are either \textit{linear} or \textit{nonlinear} in the measurement-record-conditioned quantum-averages of observables. 
To obtain the measurement-record average of the 
quantum expectation value of an observable (i.e., the linear case), it is sufficient to invoke the measurement-record average of the density matrix that arises from the unitary evolution punctuated by measurements. 
The dynamics of such an averaged density matrix can be addressed via the Lindblad formalism. 
As we shall see in the following section, Sec.~\ref{sec:Lindblad}, the averaged density matrix stabilizes at the trivial form. It is therefore insufficient for determining the nonlinear quantities that shed light on the nature of the states that result from the dynamics prescribed above. 
These nonlinear quantities are the subject of the remainder of the Paper.

\subsection{Linear observables and Lindblad evolution}
\label{sec:Lindblad}

The unconditioned density matrix $\rhobar$ is obtained by averaging the density matrix $\rho_\Record$ conditioned over records $\Record$: 
\begin{equation}
    \rhobar\equiv
    \left[\rho_\Record\right]_{\mathrm{B}}.
\end{equation}
This conditioned density matrix $\rho_\Record$, normalized, is given by 
\begin{equation}
    \rho_\Record
    = \frac{\phantom{\Tr\big(}U \Pi U \cdots U \Pi U \rho_0\, U^\dagger \Pi U^\dagger \cdots U^\dagger \Pi U^\dagger\phantom{\big)}}
    {\Tr\left( U \Pi U \cdots U \Pi U \rho_0\, U^\dagger \Pi U^\dagger \cdots U^\dagger \Pi U^\dagger\right)}\,,
\end{equation}
where $U$ are the unitary evolution operators and $\Pi$ are the record-dependent local number projectors. 
Here, we have suppressed the record indices for convenience.
The time evolution of the unconditioned density matrix $\rhobar$, from $\rho_{0}$ at the initial time $0$ to $\rhobar(T)$ at to time $T$, is obtained by averaging over the Born-distributed Poisson measurement processes. It is given by
\begin{equation}
    \rhobar(T)
    = \mathrm{e}^{-\lambda LT} \,
    {\cal T}\left\{
    \exp\left(
    \lambda\int^T \dd t\sum\nolimits_x
    \sum\nolimits_{o}
    \Pi_{t,x,o}\otimes\overline{\Pi}_{t,x,o}
        \right)
    U \rho_0\,U^\dagger\right\}
    =: e^\Lindblad\rho_0\,,
\end{equation}
where ${\cal T}$ denotes appropriate time ordering over the range $0\le t\le T$. Specifically, any pair of measurement projection operators $\Pi_{t,x,o}$ and $\overline{\Pi}_{t,x,o}$ generated by the formal exponential expression are to be inserted, respectively, into the forward unitary evolution $U$ and the reverse unitary evolution $U^\dagger$. 
The record-averaged differential evolution equation has the Gorini-Kossakowski-Sudarshan-Lindblad form
\cite{gorini1976completely,lindblad1976generators}
with jump operators $\sqrt{\lambda}\,\Pi_{x,o}$\,, i.e., 
\begin{equation}
    \partial_t\rhobar= 
    \Lindblad\rhobar = 
    -i[H,\rhobar] + \lambda\sum_{x\in L}
    \left(\sum_{o=0}^\infty\Pi_{x,o}\,\rhobar\,\Pi_{x,o}-\rhobar\right)\,.
\end{equation}
The terms proportional to $\lambda$ on the right-hand side describe measurement-related non-unitarity. 
For the system at hand, they create a dephasing in the occupation-number basis, as they leave diagonal matrix elements unchanged and damp coherences between distinct occupation number configurations. 
This allows us to identify the stationary density matrices of the system, as follows.
Local dephasing requires any stationary density matrix to be diagonal in the occupation-number basis, whereas, in any sector of fixed total particle number, the hopping term distributes the weights uniformly over the diagonal elements in that sector. 
The unique stationary state within this sector $\rhobar_{\mathrm{stationary}}^{(N)}$ is therefore given by
\begin{equation}
    \rhobar_{\mathrm{stationary}}^{(N)}
    = \frac{I_N}{\Dim_{N,L}}\,,
\end{equation}
where $I_N$ is the identity on the fixed-$N$ sector.
Every initial density matrix in such a sector converges to this state as $t\to\infty$~\cite{zhang2024criteria}.

For an initial state spanning several total-number sectors, the record-averaged evolution preserves the initial sector probabilities. 
Charge sharpening, instead, concerns the uncertainty in the \textit{total} particle number, conditioned on the measurement record. 
As shown by by~\citet{agrawal2022entanglement} for the case of $\mathrm{U}(1)$-symmetric random quantum circuits, the quantum variance of $N$ vanishes as $t\to\infty$, with a sharpening rate that differs across dynamical phases. 
In App.~\ref{Appendix: Charge Shapening} we discuss details of the analogous phenomenology for the monitored Bose-Hubbard model. 

\subsection{Record-conditioned on-site number fluctuations}
\label{sec: diagnostics}

Because the record-averaged density matrix approaches the maximally mixed state within each total-number sector, the record-averaged expectation value of an observable obeys
\begin{equation}
    \lim_{t\to\infty}\,[\braket{O}_\Record(t)]_\text{B} = \sum_Np_N\,\frac{1}{\Dim_{N,L}}\Tr I_N\, O\,,
\end{equation}
where $\braket{O}_\Record(t)=\Tr[\rho_\Record(t)\,O]$, probability $p_N$ is the initial weight of sector $N$, and $I_N$ projects onto that sector. 
These stationary averages cannot distinguish trajectory ensembles that have the same number-sector weights. 
We therefore consider record averages of quantities that depend \textit{nonlinearly} on $\rho_\Record$. 
We mention, though, that direct experimental observation of such nonlinear quantities can be challenging, owing to the difficulty in reproducing a given measurement record~\cite{fisher2023random}. 

The central nonlinear quantities we consider are the conditioned occupation-number correlators (or covariances), which have previously been investigated as diagnostics of monitored quantum systems~\cite{fuji2020measurement}. 
Owing to the two levels of averaging that can be undertaken, we may identify three variants of equal-time occupation-number correlators: the canonical correlator, the Edwards-Anderson (i.e., record-to-record) correlator, and the quantum correlator, defined as
\begin{subequations}
\begin{align}
    C_\text{can} 
    &\equiv 
    [\braket{n_x\,n_y}_\Record]_\text{B}
    - [\braket{n_x}_\Record]_\text{B}\,[\braket{n_y}_\Record]_\text{B}\,,\\
    C_\text{EA}
    &\equiv [\braket{n_x}_\Record\braket{n_y}_\Record]_\text{B}
    - [\braket{n_x}_\Record]_\text{B}\,[\braket{n_y}_\Record]_\text{B}\,,\\
    C_\text{q}
    &\equiv 
    [\braket{n_x\,n_y}_\Record
    -\braket{n_x}_\Record
     \braket{n_y}_\Record]_\text{B}\,.
\end{align}
\end{subequations}
The canonical correlator $C_\text{can}$ depends only on the unconditioned averages $[\braket{n_x\,n_y}_\Record]_\text{B}$, $[\braket{n_x}_\Record]_\text{B}$, and $[\braket{n_y}_\Record]_\text{B}$, 
all of which are constructed from linear Born-averaged observables. 
Therefore, the behavior of $C_\text{can}$ can be fully captured via the unconditioned density matrix $\rhobar$ which, at stationarity, cannot distinguish different quantum state ensembles. 
The Edwards-Anderson correlator $C_\text{EA}$ measures the covariance between the conditioned mean occupations $\braket{n_x}_\Record$ and $\braket{n_y}_\Record$ \textit{across} measurement records.
By contrast, the conditioned quantum correlator $C_\text{q}$ is the record average of the density correlation \textit{within} each record-dependent state.
The three correlators satisfy the covariance decomposition identity
\begin{equation}
    C_\text{can} = C_\text{EA} + C_\text{q}\,.
\end{equation}
This identity holds at every time. 
It decomposes the unconditioned density covariance into the covariance of conditioned means across records and the mean covariance within conditioned states. 
At stationarity, the unconditioned density matrix fixes the sum $C_\text{can}$, whereas individual contributions $C_\text{EA}$ and $C_\text{q}$ retain (the same) information about the quantum state ensemble. 

In a fixed total particle-number sector, we expect that the contributions of $C_\text{EA}$ and $C_\text{q}$ contribute to $C_\text{can}$ 
shift with measurement rate in the long-time limit: in the Zeno (i.e., high measurement rate) regime, quantum correlations are suppressed, and the Edwards-Anderson correlator is the dominant contribution to the canonical correlation. 
In contrast, quantum correlations dominate in the highly entangled regime, and the Edwards-Anderson correlator is suppressed. 
At late times, for which $\rhobar\propto I_N$, 
measurement events and unitary evolution preserve $\rhobar$ and hence $C_\text{can}$. 
Nevertheless, measurement events shift quantum correlation to Edwards-Anderson correlation. 
In contrast, unitary evolution returns Edwards-Anderson correlation to quantum correlation. 
These competing tendencies provide the key intuition that underlies the dynamical frustration in this model. 

\subsection{Limiting cases: High and low measurement rates}
\label{sec: limiting cases}

In this section, we first examine the dynamical behavior in the Zeno (i.e., frequent-measurement) regime and Mott regime (in which hopping is weak, relative to on-site repulsion).
We then construct an ensemble of Haar-random pure states in a fixed particle-number sector as a benchmark for the high-entanglement regime.

In the Zeno limit, measurements occur much faster than local number fluctuations recover,
and quantum states remain close to number product states $\ket{\nvec}\equiv\bigotimes_x\ket{n_x}$~\cite{facchi2008quantum}. 
To leading order in the hopping $J$, the dynamics can be described by a classical probability distribution over configurations associated with $\nvec$, with rare hopping processes generating transitions between them. 
At late times, the ensemble of states equilibrates with equal weights ascribed to all configurations within the fixed-$N$ sector.

For a pure state near to a particular number product state $\ket{\nvec}$, hopping modes decouple to the leading order. 
We mean by this that hopping probabilities add, with no interference between channels. 
Each pair, $\ket{\nvec}$ and $\ket{\nvec'}$, that are connected through a single hop from a certain site $x$ to a neighboring site $y$ provides a coherence generation channel. 
Treating this pair as an isolated two-state system gives the transition probability
\begin{equation}
    p_{x\to y}(t)
    = \frac{4V^2}{\omega^2}
      \sin^2\!\left(\frac{\omega t}{2}\right)\,,
\end{equation}
where $t$ is the time since the preceding  measurement on either point $x$ or $y$, 
$V\equiv J\sqrt{n_x(n_y+1)}$, 
$\Delta E\equiv U(n_y+1-n_x)$, and $\omega\equiv\sqrt{\Delta E^2+4V^2}$.
A measurement at either site resets the coherence generation process. 
The combined measurement rate is $2\lambda$. 
Averaging over the Poisson processes' exponentially distributed intervals between these measurement events gives the mean transition count per unit time for the isolated pair: 
\begin{equation}
    \Gamma_{x\to y}^{\mathrm{pair}}
    = \frac{4V^2\lambda}{4\lambda^2+\omega^2}\,.
\end{equation}
Under the Zeno assumptions
(i.e., $\lambda\gg|\Delta E|,\,|V|$), 
the corresponding leading-order hopping rate becomes 
\begin{equation}\label{eq: Zeno hopping}
    \Gamma_{x\to y}^{(2)}
    = \frac{4V^2\lambda}{4\lambda^2+\Delta E^2}
    \approx \frac{J^2n_x(n_y+1)}{\lambda}\,.
\end{equation}
For local occupation numbers of order unity, summing the allowed local hopping rates gives a rearrangement timescale of order $\lambda/(zJ^2)$, where $z$ is the lattice coordination number. 
Equilibration across the full system can take longer than this time scale, and depends on the geometry of the lattice and the system size. 

Owing to the commutation of the on-site interaction and measurement projection operators, the Zeno regime extends to the situation in which hopping and measurement are weak, relative to the interaction strength, but with measurements dominating hopping (i.e., $J\ll\lambda\ll U$). 
On-site repulsion suppresses hopping channels that have an energy difference of order $U$ between the initial and final configurations. 
When measurements are rapid compared to the hopping amplitude (i.e., $\lambda\gg|V|$), a channel having $|\Delta E|\sim U$ has
\begin{equation}
    \frac{\Gamma_{x\to y}^{(2)}}{\lambda}
    \approx \frac{4V^2}{\Delta E^2}
    \sim \Order(J^2/U^2)\,,
\end{equation}
for occupations of order $\Order(1)$. 
For channels having $\Delta E=0$, the transition rate $\Gamma_{x\to y}^{(2)}$ still obeys Eq.~\eqref{eq: Zeno hopping}. 
Thus, in the hierarchy $J\ll\lambda\ll U$, the trajectories remain close to number product states, hopping is strongly suppressed, and we once again recover Zeno behavior. 

When the measurement rate is slower (i.e., $\lambda\lesssim J$), resonant channels, for which $\Delta E=0$, give rise to a distinct, non-Zeno-like, regime. 
When $n_x=n_y+1$, the hop exchanges the neighboring occupations. 
Such channels are not suppressed by the interaction detuning. 
Therefore, number-product states connected by resonant channels develop appreciable coherence (in the number basis) between measurements, whereas the Zeno effect only suppresses coherence between configurations that are unreachable through such resonance channels.

Finally, we turn to the strongly entangled regime [i.e., for $J\gg (U,\lambda)$], in which measurements can affect correlations over large distances, even when they are infrequent at any given site.
To obtain reference values for the correlators $C_\mathrm{EA}$ and $C_\mathrm{q}$, we employ a Haar-random ensemble of pure states in a fixed total particle-number (i.e., $N$) sector. 
This provides a statistical benchmark for local fluctuations, motivated by canonical typicality~\cite{popescu2006entanglement}, without specifying the structure of the monitored quantum-state ensemble.
For each sampled state $\ket{\psi}$, we define the local occupation probabilities via 
$p_{x,o}\equiv\bra{o}\rho_{x,\psi}\ket{o}$, 
where $\rho_{x,\psi}$ is the one-site reduced density matrix given by 
$\rho_{x,\psi}\equiv 
\Tr_{\bar x}(\ket{\psi}\bra{\psi})$.  
As the sampled state varies, these probabilities obey the joint distribution~\cite{zyczkowski2001induced}
\begin{equation}
    (p_{x,0},\ldots,p_{x,N})
    \sim \operatorname{Dirichlet}(2d_0,\ldots,2d_N)\,,
    \quad\mathrm{where}\quad
    d_o=\Dim_{N-o,L-1}\,.    
\end{equation}
Here, $2d_o$ is the (real) dimension of the constrained Hilbert space associated with the remaining $L-1$ sites, which contain $N-o$ particles, compatible with occupation $o$ at site $x$; see Eq.~\eqref{eq:HilbertSD}. 
For an overview of the Dirichlet distribution, see Footnote~\footnote{The Dirichlet distribution governs the following statistics: 
(i)~Sample a point uniformly from a unit hypersphere of dimension $D=\sum_i r_i$, where the index $i$ runs over non-overlapping $r_i$-dimensional subspaces;  
(ii)~for each such $i$, we denote by $p_i$ the squared norm of the point projected on to the $d_i$-dimensional subspace. 
Then, the random variables $\{p_i\}$ obey the Dirichlet distribution $\operatorname{Dirichlet}(r_1,r_2,\ldots)$; see Ref.~\cite{Kotz2000}.}.
For each fixed measurement outcome $o$, in the limit $N,L\to\infty$ at fixed filling $\nu=N/L$, the occupation probabilities are given by 
\begin{equation}
    p_{x,o}
    \longrightarrow
    \frac{1}{1+\nu}
    \left(\frac{\nu}{1+\nu}\right)^o\,.
\end{equation}
Therefore, the quantum mean and variance of the local occupation number are given by 
\begin{equation}\label{eq: Haar mean var}
    \braket{n_x}\to\nu\,,\quad\quad
    V_{\text{q},x}\to\nu(1+\nu)\,,
\end{equation}
where $V_{\text{q},x}\equiv C_{\text{q},xx}$ is the local quantum number-variance.
At fixed positive filling, $V_\text{can}=\nu(1+\nu)$ as $N,L\to\infty$ in the fixed number sector $N$. 
Thus, in this limit, all of the unconditioned number variance resides within quantum fluctuations in the sampled pure states. 
This situation is the opposite of the Zeno case, where the quantum variance is $\Order(zJ^2\lambda^{-2})\ll \Order(1)$, and the Edwards-Anderson variance dominates.

\subsection{Entanglement entropy and quantum circuits}
\label{sec: percolandentangle}

The entanglement entropy provides a second central diagnostic of the monitored dynamical systems, complementary to the on-site number fluctuations.  
We focus, in particular, on the record average 
$[S_A(\rho_\Record)]_\text{B}$ of the record-dependent entanglement entropy $S_A(\rho_\Record)$ between region $A$ and its complement, defined via $S_A(\rho_\Record)=
-\Tr_{A}\rho_{\Record,A}
\ln \rho_{\Record,A}$; see~Refs.\cite{li2018quantum, skinner2019measurement}. 
$S_A(\rho_\Record)$ is evaluated for each trajectory, before averaging over measurement records.
This entropy encodes quantum entanglement between region $A$ and its complement by aggregating the quantum correlations across the boundary of $A$. 

In the previous subsection, we discussed the two limiting cases of high and low measurement rates. 
Focusing now on the issue of the entanglement exhibited by the monitored Bose-Hubbard model, we draw on prior work to form expectations about its development and global structure, by invoking the monitored quantum circuit framework reviewed in Ref.~\cite{fisher2023random}.

The first step is to choose a characteristic circuit time-interval $\Delta t$. 
The Bose-Hubbard model supplies a natural time-scale, via the typical time taken to recover local number fluctuations between measurements. 
We investigate this recovery time-scale in detail in Sec.~\ref{section: recovery}.
For independent Poisson measurements at rate $\lambda$ per site, the probability that a given site is measured at least once during this interval is
\begin{equation}
    p=1-\mathrm{e}^{-\lambda\Delta t}. 
    \end{equation}
This identification supplies a physical clock for the effective circuit description, and connects the measurement probability to the microscopic dynamics.

The second step involves building appropriate local quantum gates. 
The unitary Bose-Hubbard time-evolution admits a local-gate representation through a Trotter decomposition into even and odd groups of two-site blocks, each incorporating hopping and local interactions. 
In one dimension, these blocks would act on disjoint even bonds $(2x,2x+1)$ and odd bonds $(2x-1,2x)$, respectively.  
Applying the two groups in successive sub-layers produces an alternating brickwork structure, with each gate having two incoming and two outgoing legs.  
Extensions to higher dimensions are straightforward.

For the resulting monitored circuit description, we assign the interval $\Delta t$ to each matching layer. 
After each layer, local number measurements are applied independently with probability 
$p=1-\mathrm{e}^{-\lambda\Delta t}$ 
per site. 
A complete cycle therefore spans $2\Delta t$. 

This Bose-Hubbard circuit model retains two important features of the microscopic model that are not present in random quantum circuits unless additional structure is imposed.
First, its unitary gates are deterministic, and generated by the block Hamiltonians, with their action depending on $J\Delta t$ and $U\Delta t$. 
These gates also capture how the occupation numbers on neighboring sites affect hopping, as discussed in Sec.~\ref{section: recovery}. 
Second, both the unitary gates and the number measurements conserve total particle number $N$, so a trajectory that is initialized at fixed $N$ remains in that sector of the bosonic Fock space. 
Such conservation laws enrich circuit dynamics, as discovered by \citet{agrawal2022entanglement}, who demonstrated distinct charge-sharpening and entanglement transitions in $U(1)$-symmetric monitored random circuits. 
The present work considers fixed-$N$ trajectories, in which the total particle number is already sharp. 
Thus, setting aside the global charge-sharpening transition, we address the development and structure of local number fluctuations and spatial entanglement within the charge-sharp sectors.

Equipped with such a circuit model, we are now able to draw on the results of \citet{skinner2019measurement}, which connect the Hartley entropy $S_0$, the logarithm of the Schmidt rank, to a minimal cut through the space-time tensor network. 
Measurements introduce zero-cost crossings for this cut, reducing the cost of separating a subsystem from its complement. 
In their $1+1$-dimensional geometric description, weak measurements support a volume law for $S_0$, whereas sufficiently frequent measurements produce an area law. 
We note that the von Neumann and higher R\'enyi entropies also depend on the magnitudes of the Schmidt coefficients, so their transitions need not share the universality class of the Hartley entropy~\cite{jian2020measurement}.
Nevertheless, the area-to-volume law transition provides a useful geometric reference for understanding how repeated measurements restrict spatial entanglement. 
With a view to capturing the time-evolution more accurately, and bearing in mind the absence of a significant computational advantage of quantum circuits over quantum trajectories, we have adopted the quantum trajectory scheme, which we now employ as our primary tool for investigating numerically the monitored Bose-Hubbard model. 
Here, we use entanglement entropy $[S_A(\rho_\Record)]_\text{B}$ as a global probe of the dynamics of the system that is complementary to the quantum number-variance, $V_\mathrm{q}$ (introduced in Sec.~\ref{sec: diagnostics}), which serves as a local probe of scrambling and fluctuation recovery. 


\section{Quantum trajectory simulations}
\label{section: quantum trajectories}

Having introduced the model and key diagnostics in Sec.~\ref{sec: the model}, and analyzed the diagnostics in various limiting cases there, we now turn to the more general case, which we examine in detail using quantum trajectory simulations. 
We performed Monte Carlo simulations of quantum trajectories of the monitored Bose-Hubbard model, focusing on one-dimensional open-boundary lattices, always considering pure-state evolution using matrix product (MPS) methods; see, e.g., \cite{bonnes2014superoperators}. 
We conducted benchmark simulations at the following parameter values: 
$J/U=0.1$ and $\lambda/U=0.1$ 
(interaction-dominated regime); 
$J/U=1$ and $\lambda/U=0.1$ 
(highly entangled regime); and 
$J/U=1$ and $\lambda/U=5$ 
(strong-measurement (i.e., Zeno) regime). 
We supplemented these benchmarks with one-parameter scans as well as a separate survey of the $(J/U,\lambda/U)$ plane in order to characterize crossovers in the diagnostic quantities described in Sec.~\ref{sec: diagnostics}. 
In App.~\ref{Appendix: QT validations}, we provide details of the late-time stability and system-size dependence of quantum-trajectory behavior as validation of the results given in the present Section.

\begin{figure}[tbp]
    \centering
    \includegraphics[width=\columnwidth]{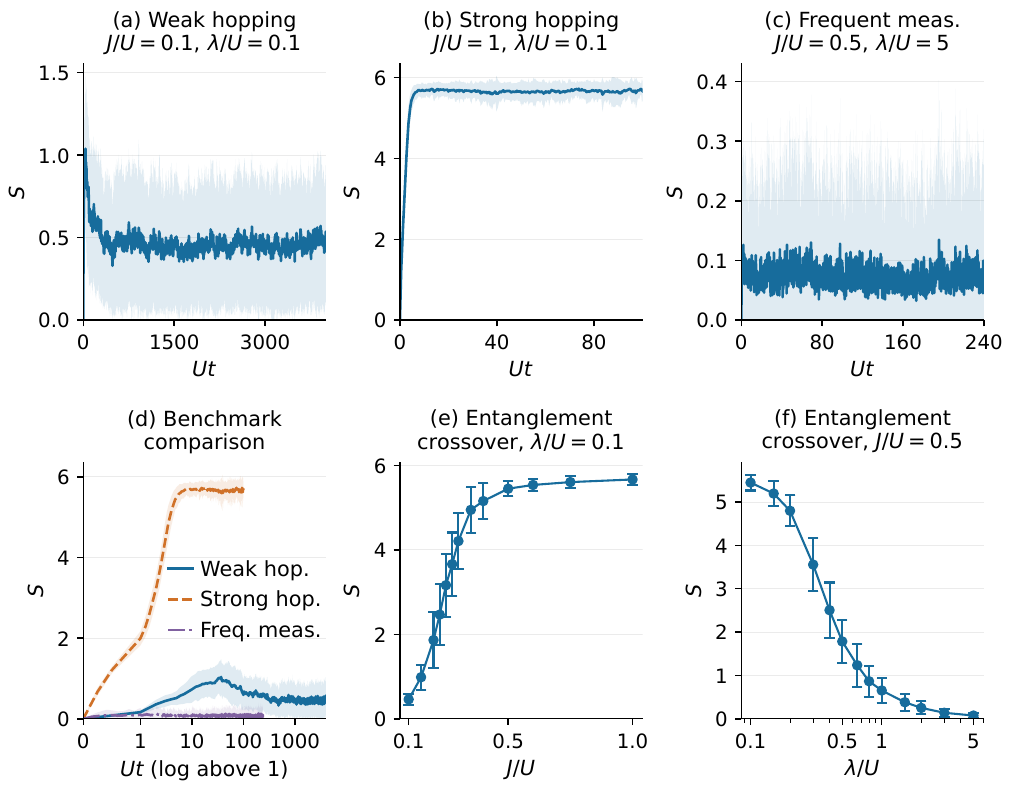}
    \caption{
        Trajectory half-chain entanglement $S_{L/2}$ dynamics and parameter crossovers.
        The simulations use an open chain with $L=N=48$ (i.e., unit filling), local occupation cutoff $n_x\leq6$, and MPS bond dimension $\chi=400$.
        Each parameter set results from $100$ trajectories, all initialized to the product state $\ket{1}^{\otimes L}$.
        Panels~(a) to (c): 
        Mean entanglement entropy histories for weak hopping, $(J/U,\lambda/U)=(0.1,0.1)$; 
        strong hopping, $(1,0.1)$; 
        and frequent measurements, $(0.5,5)$;  
        respectively.
        Panel~(d): 
        Entanglement entropies~(a), (b) and (c), overlaid for comparison.
        The time axis is linear for $Ut\leq1$ and logarithmic for $Ut>1$. 
        Lines and shaded bands in panels~(a) to (d) show trajectory means and trajectory-to-trajectory standard deviations, respectively. 
        Panel~(e): 
        Late-time entanglement entropy versus hopping strength at $\lambda/U=0.1$. 
        Panel~(f): 
        Late-time entanglement entropy versus measurement rate at $J/U=0.5$.
        Panels~(e) and (f): 
        For each trajectory, the entanglement entropy is first averaged over a time window around its final time, $0.8T\leq t\leq T$.
        The final time $T$, which varies with the parameters, was chosen to be long enough to ensure stabilization.
        These time-window-averaged entropies are then averaged over trajectories. 
        In these two panels, the points and error bars respectively show means and standard deviations (across trajectories) of these entropies.
    }
    \label{fig:QT_entropy}
\end{figure}

Figure~\ref{fig:QT_entropy} illustrates the dynamics of the entanglement entropy $S_{L/2}$ between the left and right halves of the system.
Panel~(a): The weak-hopping case exhibits a sharp initial rise in $S_{L/2}$, followed by a slow relaxation to a nonzero value. 
Panel~(b): The high-entanglement case, by contrast, exhibits a rapid increase in $S_{L/2}$, which reaches a plateau. 
This plateau is, however, a spurious consequence of the finite bond dimension $\chi$ of the MPS method, which limits the entanglement entropy to $\ln\chi$ (which for the shown case is $\ln 400\approx 5.99$). 
Panel~(c): Frequent measurements keep the entropy small. 
Panel~(d): The combined comparison highlights the  differences in both 
(i)~the magnitude of the entanglement entropy and 
(ii)~the timescales at which the respective systems stabilize. 
Panel~(e): 
Here, we fix $\lambda/U=0.1$ and study the variation of entanglement entropy with $J/U$. 
The entropy increases with increasing hopping, crossing over from the Mott regime to the high-entanglement regime, as evidenced by the saturation of $S_{L/2}$ at the MPS bound, $\ln\chi$. 
Panel~(f): 
Here, we fix $J/U=0.5$ and study the variation of entanglement entropy with $\lambda/U$. 
The entropy decreases with increasing measurement rate, crossing over from the high-entanglement regime to the Zeno regime. 
Again, we see the effect of the MPS bound on $S_{L/2}$ for states of high entanglement. 
These finite-size, finite-time scans do reveal crossovers but, owing to numerical limitations, we are unable to establish the existence of sharp dynamical phase transitions between these various regimes in the large-system limit. 

\begin{figure}[tbp]
    \centering
    \includegraphics[width=\columnwidth]{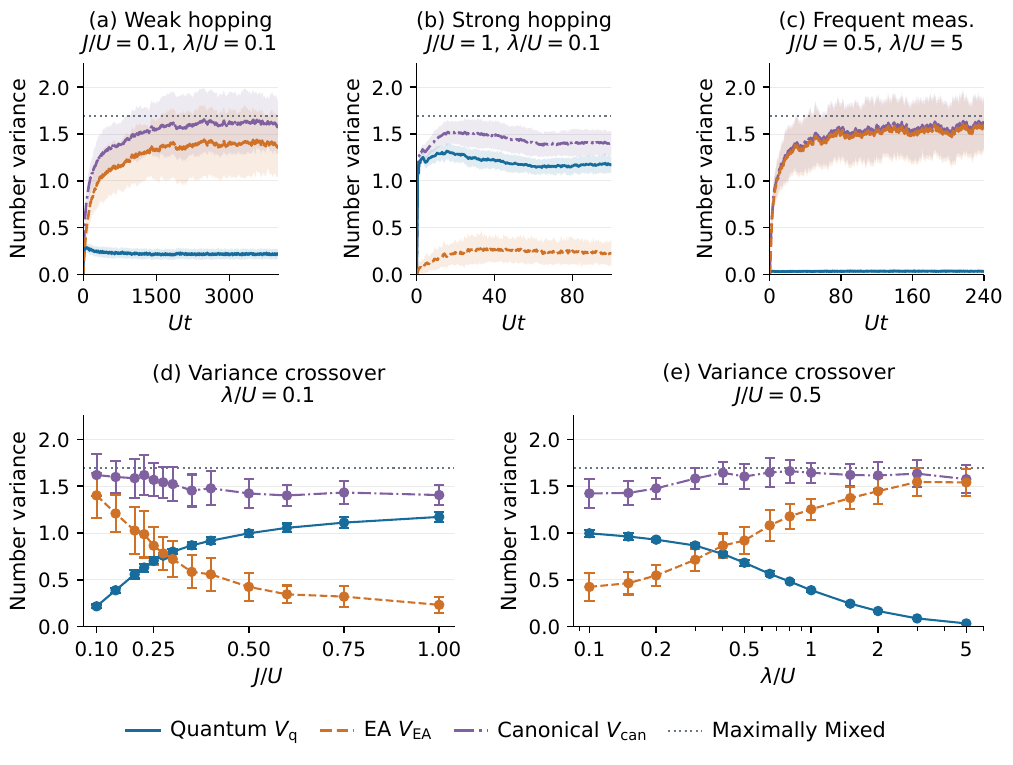}
    \caption{
    On-site occupation-number variances: 
    quantum $V_\mathrm{q}$, 
    Edwards-Anderson $V_\mathrm{EA}$, and 
    measured total $V_\mathrm{can}=V_\mathrm{q}+V_\mathrm{EA}$. 
    These quantities are averaged over lattice sites. 
    Panels~(a) to (c) illustrate the dynamics of the various variances for three representative parameter combinations, as indicated on the plots. 
    Panels~(d) and (e) show sweeps across hopping [panel~(d)] and measurement rate [panel~(e)] for the long-time stabilized quantities. 
    Panel~(d) shows that the dominant source of canonical variance crosses over, from $V_\mathrm{EA}$ to $V_\mathrm{q}$, as the hopping is increased. 
    Panel~(e) shows that the dominant source of canonical variance crosses over, but now from $V_\mathrm{q}$ to $V_\mathrm{EA}$, as the measurement rate is increased. 
    These observations about the characteristic behavior of the system are not visible to the measurement-record-averaged density matrix, which governs the behavior of $V_\mathrm{can}$.
    In all panels, the gray dotted line indicates $V_{\mathrm{can}}\approx 1.69$ for the maximally mixed state, and simulation settings, time windows, and sample-standard-deviation conventions are as in Figure~\ref{fig:QT_entropy}.
    }
    \label{fig:QT_variance}
\end{figure}

Figure~\ref{fig:QT_variance} shows how the spatially averaged local number-variance is distributed between quantum and Edwards-Anderson contributions. 
The quantum contribution dominates in the high-entanglement case in panel~(b), whereas the Edwards-Anderson contribution dominates under the frequent-measurement case shown in panel~(c). 
The weak-hopping case shown in panel~(a) is also dominated by record-to-record (i.e., Edwards-Anderson) fluctuations, although a nonzero quantum contribution remains. 
In the hopping sweep shown in panel~(d), $V_\mathrm{q}$ increases with $J/U$, whereas $V_\mathrm{EA}$ decreases. 
Panel~(e) shows a decreasing $V_\mathrm{q}$ and an increasing $V_\mathrm{EA}$, as the measurement rate is increased. 
As noted in the caption to Ft.~\ref{fig:QT_variance}, this crossover is a feature of the ensemble of quantum states arising at long times. 
It cannot be seen purely from measurement-record-averaged density matrix, which stabilizes at the maximally mixed state in any fixed particle-number sector and thus fixes $V_\text{can}$. 
The decomposition, 
$V_\mathrm{can}=V_\mathrm{q}+V_\mathrm{EA}$, 
is, however, parameter dependent and serves as a key diagnostic of the underlying ensemble of states.

The observed value of $V_\text{can}$ differs from the predicted value of $\nu(1+\nu)=2$ (recalling that  $\nu\equiv N/L$), corresponding to the maximally mixed state at fixed particle number, given in Sec.~\ref{sec: the model}.
We ascribe this difference to the local occupation-number cutoff and the finite system-size used in the simulations.
To refine our estimate for $V_\text{can}$, we account for these constraints by considering the maximally mixed state associated with the restricted Hilbert space. 
In this state, the probability of occupation at a given site is then proportional to the number of admissible configurations at the remaining $L-1$ sites. 
We have counted these configurations computationally, using dynamic programming. 
For $L=N=48$ and $n_{x}\le 6$, this gives the stationary reference value $V_\mathrm{can}\approx 1.69$. 
As is evident in panels~(a) and (c), the refined value of $V_\mathrm{can}$ is consistent with the late-time values resulting from our simulations. 
The simulated values of $V_\mathrm{can}$ shown in panel~(b) are smaller than the refined estimate of $1.69$. 
This difference can be attributed to the MPS bond-dimension cutoff, which subjects the quantum variance to an artificial downward pressure. 
Quantum variance, which is promoted by coherent particle hopping, is suppressed by the bond-dimension cutoff, which leads to the under-representation of higher-order hopping processes. 

\begin{figure}[tbp]
    \centering
    \includegraphics[width=\columnwidth]{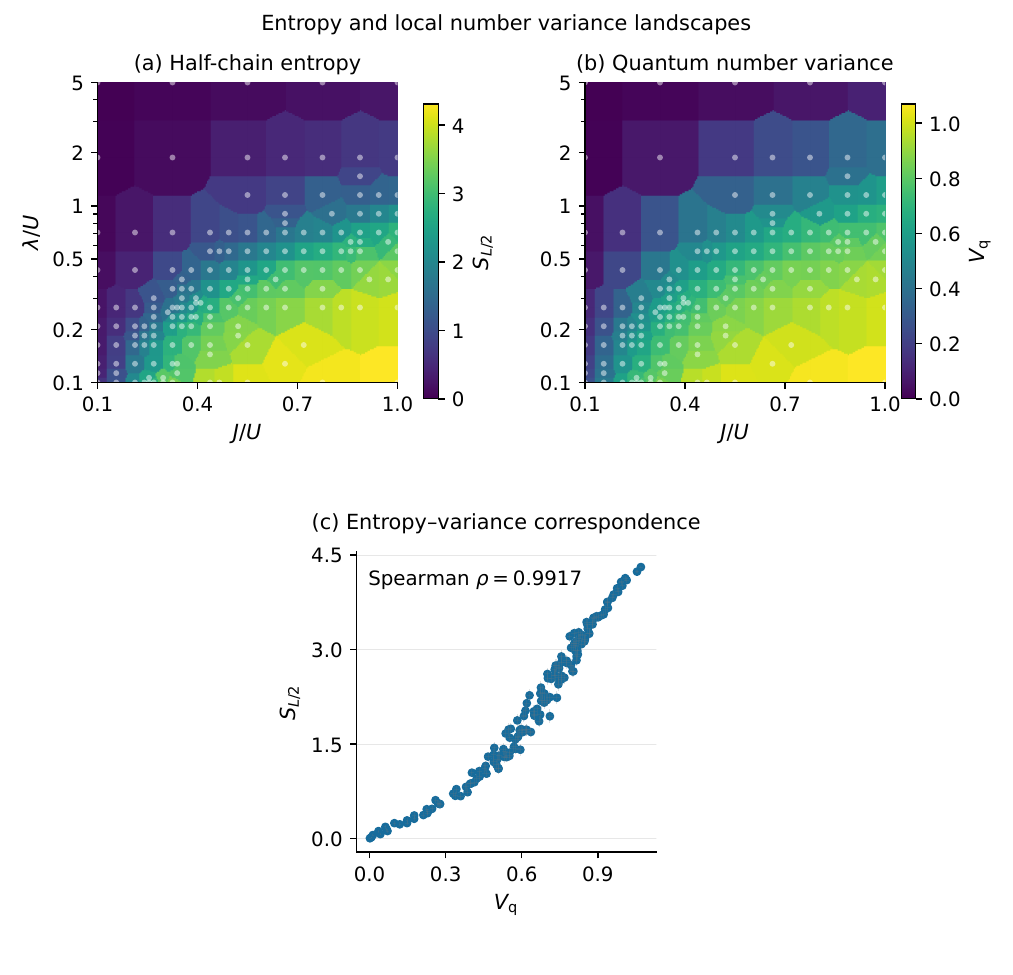}
    \caption{
    Half-chain entanglement entropy $S_{L/2}$ and on-site quantum occupation-number variance $V_\mathrm{q}$ across the $(J/U,\lambda/U)$ parameter plane. 
    Simulations use an open chain with $L=N=32$, local occupation cutoff $n_x\leq4$, and MPS bond dimension $\chi=100$. 
    Each parameter point results from $64$ trajectories initialized in a ground state obtained by DMRG. 
    At each parameter point, the value is the trajectory mean at the final time. 
    Simulation durations vary with the parameters. 
    Panels~(a) and (b) show $S_{L/2}$ and $V_\mathrm{q}$, respectively. 
    White dots mark sampled parameter points, and colors are assigned from the nearest sampled point in the plotted coordinates. 
    Panel~(c) compares the two observables for the same parameter points, revealing a strong positive association.
    }
    \label{fig:QT_landscape}
\end{figure}

Figure~\ref{fig:QT_landscape} surveys more comprehensively the half-chain entanglement entropy $\bar S_{L/2}$ and local quantum number variance $V_\mathrm{q}$ across the sampled $(J/U,\lambda/U)$ plane. 
Both quantities are large at stronger hopping, less frequent measurements, and decrease towards the more frequent measurement region and the weaker hopping region. 
Panel~(c) shows a strong positive association between the values of $S_{L/2}$ and $V_\mathrm{q}$ across the same simulation points, suggesting that the crossovers in the two data sets are governed by the same underlying phenomenology. 

At the lowest measurement rates that we have explored, the crossover in both $S_{L/2}$ and $V_\mathrm{q}$ occurs at a hopping value $J/U\approx 0.3$, close to the Mott-to-superfluid quantum critical point at unit filling in the Bose-Hubbard model, i.e., $J_\mathrm{c}/U=0.297\pm0.01$~\cite{kuhner2000one}. 
This correspondence suggests that the competition between hopping and on-site repulsion, which underlies the ground-state transition, also governs the local number-fluctuation dynamics and entanglement growth under monitoring.

\begin{figure}[tbp]
    \centering
    \includegraphics[width=\columnwidth]{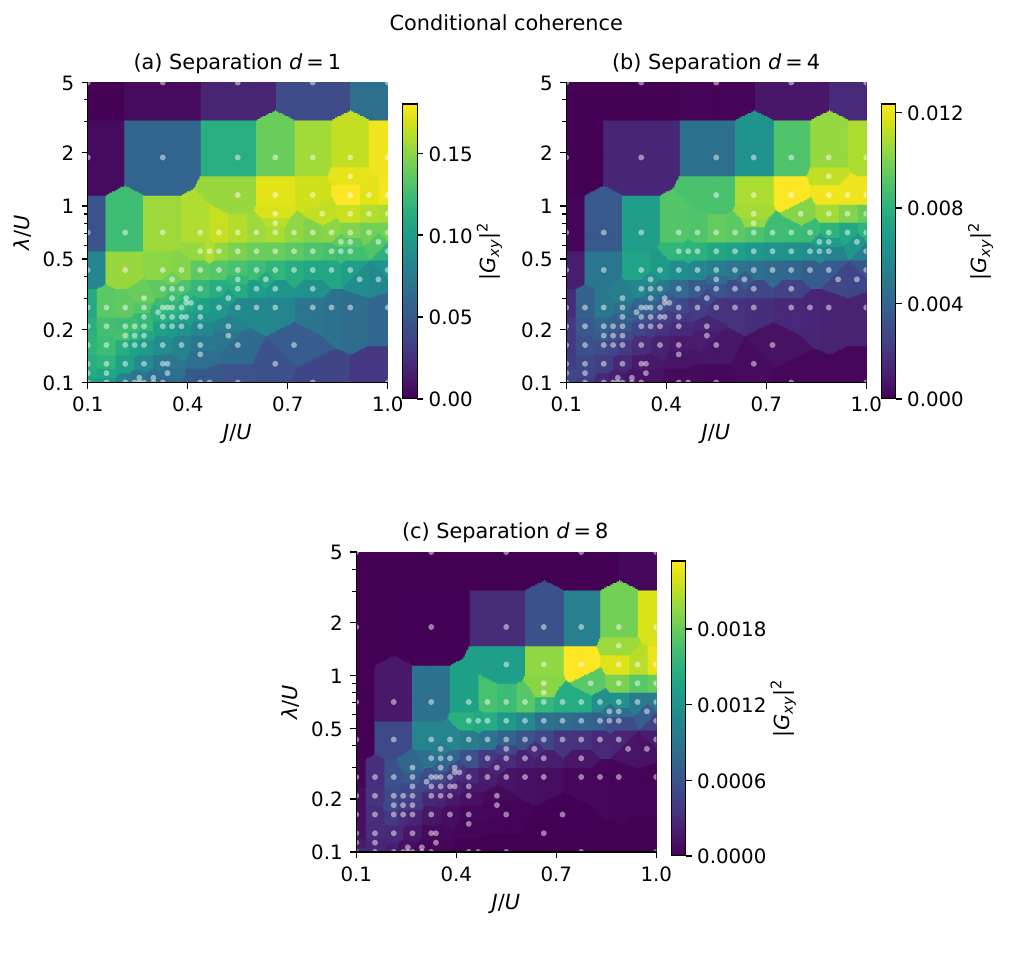}
    \caption{
        Norm-squared trajectory-average 
        $\big[\,\vert{G_{ij}}\vert^{2}\,\big]_\mathrm{B}$
        of the conditioned one-particle coherence $G_{ij}\equiv\braket{b_i^\dagger 
        b_j^\MphD}_\Record$. 
        Panels~(a) to (c) address separations $d=|i-j|$ at $d=1,4,8$, respectively. 
        Simulations use the same configuration as Figure~\ref{fig:QT_landscape}.
        Squared magnitudes are averaged over bulk pairs with both sites in the range $5$ to $28$ of the one-dimensional chain, and averaged over each trajectory's final $20\%$ of time-evolution, and finally averaged over trajectories.
    }
    \label{fig:QT_coherence}
\end{figure}

Figure~\ref{fig:QT_coherence} reveals nonmonotonic behavior in the mean square conditioned one-body coherence, defined via 
\begin{equation}
    \big[\,|G_{ij}|^2\,\big]_\mathrm{B}
    \equiv\big[\,
    |\braket{b_i^\dagger\, b_j^\MphD}_\Record|^2\,
    \big]_\mathrm{B}\,.
\end{equation}
We note that coherence is strongest in the crossover region (identified via $S_{L/2}$ and $V_\mathrm{q}$ in Fig.~\ref{fig:QT_landscape}) and falls off elsewhere. 
The enhancement in coherence in the crossover region suggests a competition between coherence generated continually by hopping and its sporadic disruption by measurements, even in the high-entanglement regime. 
We examine this microscopic interpretation in Sec.~\ref{sec: coherent-on-coherence}.

\section{Local number fluctuation recovery}
\label{section: recovery}

When the hopping and measurement rate parameters put the system in the crossover regime observed in Sec.~\ref{section: quantum trajectories}, small regions of the system are likely to undergo substantial unitary evolution between measurements. 
Hopping then substantially rebuilds the local number fluctuations and entanglement that a measurement disrupts.
The extent of the local recovery depends on how quickly these fluctuations develop, how large they become, and how frequently measurements disrupt them. 
To determine how this local process contributes to the entanglement structure of the system requires, in addition, understanding the spreading of correlations in space and time. 
In the present Section, we investigate the local dynamical behavior with a view towards understanding the recovery mechanism of the local number fluctuations.

To be concrete, we consider subsystems initialized to be close to number product states. 
In the Zeno regime, the states remain close to number product states, and hopping mainly produces slow changes between such states. 
For smaller measurement rates, unitary evolution has more time to develop fluctuations between measurements.  
Motivated by this, we isolate spatial regions of small sizes, each initialized in its unit-filled number product state, i.e., filling $\nu=N/L=1$ and initial state  $\ket{1,1,\ldots,1}$. 
Attention to isolated regions is further motivated via the observation that at the level of the mean-field approximation, setting to zero the amplitudes $\langle b\rangle$ for the sites adjacent to the subsystem eliminates all coupling to the remainder of the system. 
This prohibits the development of any correlation between the two. 
Furthermore, this prescribed boundary approximation ensures that hopping and entanglement remain internal to the subsystem.

Preparation of the system in number-product states has been a fruitful area of research on the Bose-Hubbard model undergoing quenches in the interaction strength. 
\citet{cramer2008exact} establish that, in one dimension, after a quench to $U=0$, the relaxation of the single-site density matrix takes a Gaussian form. 
This means that, starting from a uniform number product state with $m$ particles per site, the long-time, one-site state $\rho_\mathrm{G}$ has characteristic function
\begin{equation}
\label{eq: gaussian quench recovery}
        \chi_\mathrm{G}(\alpha,m)
        \equiv\operatorname{Tr}\!\left(
        \rho_\mathrm{G}\,
        \mathrm{e}^{\alpha b_i^\dagger-\alpha^*b_i}\right)
        =\mathrm{e}^{-(m+1/2)|\alpha|^2}\,, 
\end{equation}
with the thermodynamic limit taken before the late-time limit. 
At unit filling (i.e., $m=1$), its number variance is $2$, consistent with our limiting-case analysis~\footnote{Subsequent work includes that of \citet{barmettler2012propagation}, which studied quenches in the interaction, from unit filling, by employing an analytical description in terms of doublon-hole excitations. 
Via this efficient description, they obtained  results for entanglement development in the free and in the strongly interacting limits. 
}.

In what follows, we consider the three-site (i.e., trimer) model analytically, and compare the results with numerical studies of somewhat larger subsystems. 
Our aim is to determine the onset, magnitude, and speed of the recovery of local number-fluctuations as a function of $J/U$. 
From this, we define the $(J/U)$-dependent characteristic recovery rate. 
We then compare it with the behavior of the entanglement entropy and quantum-variance across the $(J/U,\lambda/U)$ plane, finding that it coincides well with the crossover previously identified in Sec.~\ref{section: quantum trajectories}.
Continuing with our study of the larger subsystems, we also examine how a single measurement changes the conditioned coherence as well as how occupation-dependent resonances modify recovery at weak hopping. 
These calculations furnish us with a microscopic interpretation of the recovery scales and coherence enhancement observed in the trajectory simulations on the large, monitored system reported in Sec.~\ref{section: quantum trajectories}.

\subsection{Trimer model}
\label{sec: trimer}

Consider an isolated open chain of three sites, initialized in the number state $\ket{1,1,1}$ and evolving according to the Bose-Hubbard Hamiltonian. 
The trimer system can be diagonalized explicitly, as shown in App.~\ref{Appendix: trimer}. 

\begin{figure}[tbp]
    \centering
    \includegraphics[width=0.5\columnwidth]{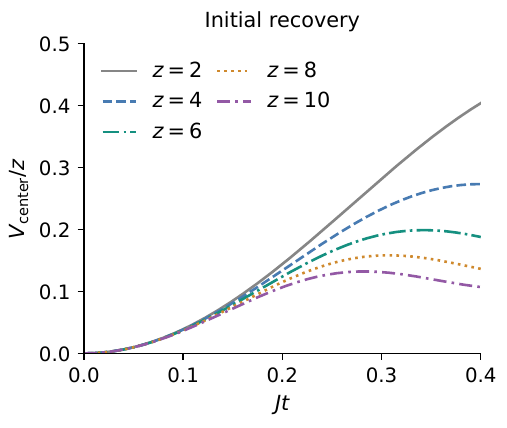}
    \caption{
        Dependence of the on-site number-variance recovery on time and coordination number at times shortly after initialization. 
        We show results for isolated star geometries with a center site and $z=2,4,6,8,10$ neighbors, initialized in number product states with unit filling per site, evolved at $J/U=0.5$. 
        Observe that the variances at the central sites, divided by $z$, have common leading behavior $4(Jt)^2$. 
        The $z=2$ geometry is the open trimer.
    }
    \label{fig:recovery_initial}
\end{figure}

We focus on the instantaneous local number variance, given by $V_x(t)=\langle n_x^2\rangle-\langle n_x\rangle^2$.
For small times $t$, the exact trimer solution gives, for the local number-variance at the center site, 
\begin{equation}\label{eq: variance center site}
    V_\text{center}(t)=8J^2t^2-\left(\frac{52}{3}J^4+\frac{2}{3}J^2U^2\right)t^4+\Order(t^6)\,.
\end{equation}
The leading recovery comes from hopping between the center and its two neighbors. Hopping produces superpositions of different local occupations, so both number fluctuations and entanglement develop as the system evolves. 
For larger subsystems, initialized at the number-product state with unit-filling per site, we have 
\begin{equation}\label{eq: short t recovery}
    V_x(t)=4z_xJ^2t^2+\Order(t^4)\,,
\end{equation}
where $z_x$ is the coordination number of site $x$. At leading order, the recovery is proportional to $z_x$ and independent of $U$, and applies in any geometry. 
Only those bonds incident on site $x$ contribute at this order; interactions and hopping paths through more distant sites first enter at order $t^4$. 
Figure~\ref{fig:recovery_initial} shows the on-site variance for a suite of small systems, divided by the appropriate coordination number. 
All curves concur at short times and separate as higher-order terms become appreciable, further justifying the $z_x$ dependence shown in Eq.~\eqref{eq: short t recovery}.

\begin{figure}[tbp]
    \centering
    \includegraphics[width=0.5\columnwidth]{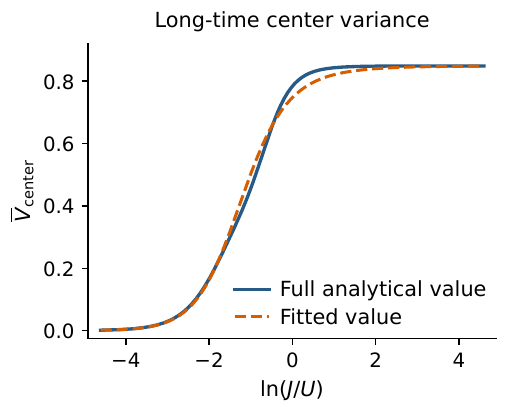}
    \caption{
        Exact and interpolating values of the long-time average of the variance of the occupation number at the central site $\overline{V}_\text{center}$ of the isolated trimer, initialized in $\ket{1,1,1}$, as a function of $\ln(J/U)$. 
        The curve displays the crossover from interaction-suppressed fluctuations to the finite reference value given in Eq.~\eqref{eq: recovery variance reference}.
    }
    \label{fig:recovery_trimer_V_avg}
\end{figure}

To shed light on the issue of the magnitude of the long-time recovery of the local number-fluctuations, we return to the $L=3$ (i.e., trimer) case. 
This quantity does not in general stabilize over time. 
Nevertheless, it is characterized by its long-time average, 
\begin{equation}
\overline{V}_x
\equiv
\lim_{T\to\infty}T^{-1}\int_0^T V_x(t)\,dt, 
\end{equation}
which depends only on the ratio $J/U$.
Let us investigate the behavior of this quantity on the central site of the trimer, $\overline{V}_\mathrm{center}$, as a function of $J/U$.  
In the interaction-dominated regime (viz., $J/U\ll1$), the recovered variance is quadratically suppressed by the interaction strength:
\begin{equation}\label{eq: recovery reference}
    \overline{V}_\text{center}
    =\frac{62}{5}(J/U)^2+\Order\big[(J/U)^4\big]\,.
\end{equation} 
In the opposite, hopping-dominated limit (viz., $U/J\ll1$), this time-averaged variance approaches a finite constant value~\footnote{
    We draw attention to the following subtle point. 
    The definition in Eq.~\eqref{eq: recovery variance reference} has the infinite-time average taken at nonzero interaction prior to sending $(U/J)$ to zero. 
    If one were to take the limits in the opposite order, one would instead find $\overline{V}_\text{center}=7/8$.
    The difference arises because setting $U=0$ would lead to non-generic coinciding periodicities in the quantum-state oscillations.}: 
\begin{equation}\label{eq: recovery variance reference}
    V_\mathrm{ref}
    \equiv\lim\limits_{(U/J)\,\to\,0}\overline{V}_\text{center}
    \approx 0.849\,.
\end{equation}
We can approximate $\overline{V}_\text{center}$ 
at intermediate values of $J/U$ by fixing the constant and quadratic coefficients in the denominator using the asymptotic limits discussed above, and then selecting the linear coefficient via a least-squares fit to the (available but cumbersome) exact form; see Fig.~\ref{fig:recovery_trimer_V_avg}. 
Thus, we obtain
\begin{equation}\label{eq: V_center approx}
    \overline{V}_\text{center}\approx
    \frac{1}{V_\mathrm{ref}^{-1}+0.080(U/J)+(5/62)(U/J)^2}\,.
\end{equation}
which gives a benchmark for the magnitude of the eventual recovery across the full range of values of $J/U$ which we employ in subsequent sections. 

\subsection{Recovery scales and monitored dynamics}
\label{sec: revover and monitor}

To characterize the time it takes for the system to recover its local number fluctuations, we introduce a threshold value $fV_\mathrm{ref}$ as a fraction $f$ of the late-time, large $J/U$ value $V_\mathrm{ref}$. 
For any fixed $f$ and $J/U$, we define the first crossing time $\tau_\mathrm{f.c.}$ to be the earliest time at which the variance reaches the value $fV_\mathrm{ref}$.
(If a first crossing does not occur, we leave $\tau_\mathrm{f.c.}$ undefined.)\thinspace\ 
For a sufficiently small threshold parameter $f$, the first crossing occurs within the quadratic regime given in Eq.~\eqref{eq: short t recovery}. 
The corresponding first crossing time is then given by 
\begin{equation}\label{eq: quadratic recovery time}
    \tau_\text{f.c.}\simeq\frac{\sqrt{fV_\mathrm{ref}}}{2J\sqrt{z}}\,,
\end{equation}
where $z=2$ for the trimer case relevant to the one-dimensional lattice. 
Extending the same first crossing time construction to other fillings or geometries requires knowledge of the corresponding recovery curve and variance reference analogous to Fig.~\ref{fig:recovery_trimer_V_avg}. 
For comparison with quantum trajectory results for the one-dimensional open lattice, we retain the quartic correction to the early-time variance recovery, Eq.~\eqref{eq: variance center site}, and denote the first crossing time obtained from the truncated expression by $\tau_\text{f.c.}^{(4)}$. 
This estimate of $\tau_\text{f.c.}$ includes both the initial recovery from hopping and the first correction from interactions.

At any specified value of $J/U$, we use the recovery time-scale obtained from the trimer model to identify a characteristic measurement rate in the monitored full-sized system as follows. 
Recall that, with measurements, each site of the full-sized system is measured independently at a Poisson rate of $\lambda$. 
Then the probability that all three sites of a given trimer subsystem remain unmeasured for a time $\tau$ is $P_0(\tau)=e^{-3\lambda\tau}$. 
Therefore, allowing all three sites to recover to the threshold value, gives us the characteristic measurement rate
\begin{equation}\label{eq: recovery measurement rate}
    \lambda_\text{f.c.}=\frac{1}{3\tau_\text{f.c.}^{(4)}}\,.
\end{equation}
Below this measurement rate, the center of the trimer has sufficient time to recover to the threshold value, owing to the fact that neither the center nor its neighbors have, on average, been measured before the first crossing. 
On the other hand, above this measurement rate, at least one of the three trimer sites is likely to have been measured, which once again disrupts the recovery of the subsystem. 
At least in regimes in which nearest neighbors play the primary role in the dynamics of recovery, this characterization in terms of trimer subsystems is sufficient for developing a picture of the behavior of the system as a whole. 
We note that, of course, a measurement in an entangled lattice sharpens only the measured site and does not reset the entire trimer state to a number product state. 
Thus, the the trimer model is valid for establishing a characteristic time-scale, but is not a precise representation of the exact quantum evolution of every trimer subsystem. 

\begin{figure}[tbp]
    \centering
    \includegraphics[width=\columnwidth]{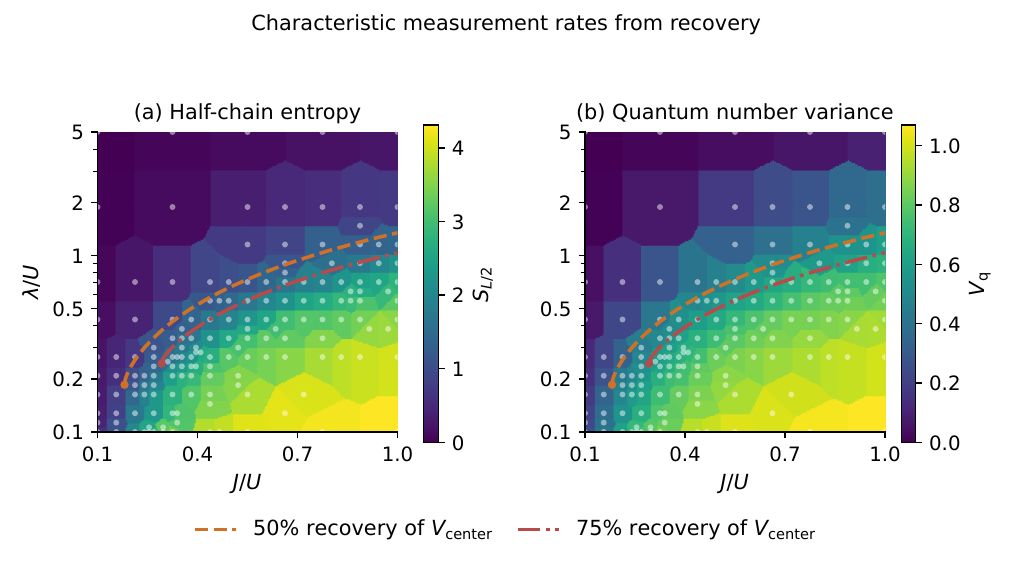}
    \caption{
        Characteristic measurement rate $\lambda_\text{f.c.}/U$ obtained from on-site number fluctuation recovery in the trimer model (dashed lines) coincides with the monitored crossover in half-chain entropy [panel~(a)] and average local quantum number variance [panel~(b)]. 
        Backgrounds show the final-time trajectory averages of $S_{L/2}$ and $V_\mathrm{center}$; see Fig.~\ref{fig:QT_landscape} for details of these averages. 
        In each panel, the two guide curves correspond to characteristic measurement rates $\lambda_\text{f.c.}$ constructed using first-crossing thresholds $f$ of $50\%$ and $75\%$ of $V_\mathrm{ref}$, as explained in Sec.~\ref{sec: revover and monitor}. 
        The guide curves terminate at the points below which the hopping strength is too weak to support the respective threshold variances.
    }
    \label{fig:recovery_QT_overlay}
\end{figure}

Figure~\ref{fig:recovery_QT_overlay} shows the characteristic measurement rates for $50\%$ and $75\%$ recovery, overlaid on the entanglement entropy and quantum number-variance landscapes. 
We draw attention to the agreement -- in scale and trend -- between the characteristic measurement rate $\lambda_\text{f.c.}$ (derived from the trimer) and the measurement rate at which crossover between the regimes of (i)~high and (ii) low entanglement and quantum number-variance.
This agreement supports the relevance of local recovery as the mechanism behind the crossover observed in the quantum trajectory simulations.
To recapitulate, when measurements are typically made before the number-fluctuations have had time to recover, the system can sustain an on-site number-sharp, low-entanglement state reminiscent of the Mott ground state. 
On the other hand, when the measurement rate is low, subsystems are likely to evolve without the interruption of measurements, and thus have time to establish higher entanglement and on-site number fluctuations. 
Nevertheless, we do not think it appropriate to say that superfluidity survives, owing to the disruption of coherence caused by measurements, which we turn to in the next section. 
Furthermore, we note that the trimer-model description regime breaks down in this regime, owing to the development of significant correlations between subsystems. 
Thus, it does not provide a reliable guide in this regime. 

\subsection{Conditioned coherence enhancement}
\label{sec: coherent-on-coherence}

Figure~\ref{fig:QT_coherence} shows that the averaged coherence $[|G_{xy}|^2]_\mathrm{B}$ varies nonmonotonically across the parameter plane, being enhanced over the crossover region between the highly entangled and on-site number-sharp regimes. 
In contrast to this enhancement, $[|G_{xy}|^2]_\mathrm{B}$ remains small for the parameter space regions on either side of the crossover.
In the Zeno and the Mott regimes, $[|G_{xy}|^2]_\mathrm{B}$ falls exponentially with separation, due to the lack of extended correlations. 
For the high-entanglement regime, the trajectory mean of $|G_{xy}|^2$ observed in Fig.~\ref{fig:QT_coherence} also displays small coherence amplitudes despite the presence of a high entanglement entropy. 
This regime displays a rather curious distinction from the superfluid ground state of the hopping-dominated Bose-Hubbard system, for which long-ranged coherence is a key feature that underlies high entanglement. 
This small coherence is further explored in App.~\ref{app: suppression of coherence}, in which we employ the Haar-random ensemble benchmark presented in Sec.~\ref{sec: limiting cases} to provide an analytical explanation for the low coherence of the hopping-dominated regime of the monitored system.

We now develop a picture that aims to explain the enhancement of coherence in the crossover regime. 
To do this, we focus on small systems that have been subjected to a single measurement, following a period of unitary evolution from some initial pure state. 
We note that a single number measurement can increase the Born-outcome average of the \textit{amplitude} of the coherence between two unmeasured nearby sites. 
To see this, consider 
$G_{xy}=\langle b_x^\dagger b_y^\MphD\rangle$ 
on probe sites $x$ and $y$, and a number measurement on a different, non-probe site $w$. 
Let $p_o$ be the Born probability of outcome $o$, and let $G_{xy}^{(o)}$ be the coherence in the corresponding (normalized) conditioned state. 
Since the measurement projectors on site $w$ commute with 
$b_x^\dagger b_y^\MphD$, 
the outcome average preserves the complex coherence 
$\sum_o p_o\,G_{xy}^{(o)}=G_{xy}$, 
and its squared amplitude 
$\vert G_{xy}\vert^{2}$ 
obeys 
\begin{equation}\label{eq: conditioned coherence gain}
    \begin{aligned}
        \Delta Q_{xy}(t,w)
        &\equiv\sum\nolimits_o p_o\,|G_{xy}^{(o)}|^2-|G_{xy}|^2\\
        &=\sum\nolimits_o p_o\,|G_{xy}^{(o)}-G_{xy}|^2\geq0\,.
    \end{aligned}
\end{equation}
The gain $\Delta Q$ depends on how much the conditioned coherence varies across measurement outcomes. 
A particular outcome can still decrease the amplitude of the coherence $|G_{xy}|$.

\begin{figure}[tbp]
    \centering
    \includegraphics[width=\columnwidth]{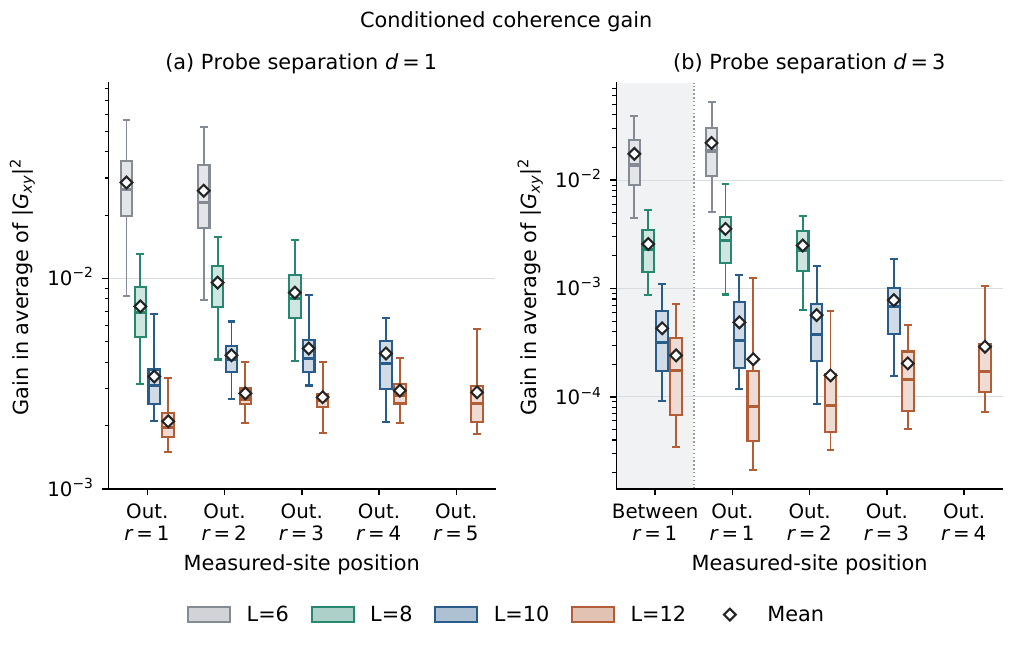}
    \caption{
        Spatial dependence of the gain in the record-average $[\vert G_{xy}\vert^2]_\mathrm{B}$ of one-body coherence, defined in Eq.~\eqref{eq: conditioned coherence gain}. Open chains with $L=N=6,8,10,12$ evolve from unit-filled number-product states at $J=U=1$ before a single number-measurement at a non-probe site. 
        The measurement time is chosen at random from the range $5\leq Jt\leq20$, with every measurement applied to a fresh unmeasured state and all outcomes averaged with their Born probabilities. 
        Probe separations $d\equiv\vert{x-y}\vert$ 
        are $d=1$ [panel~(a)] and $d=3$ [panel~(b)]. 
        Distance between the measured site and the nearest probe is $r\equiv\min(|w-x|,|w-y|)$. 
        Boxes span the weighted inter-quartile ranges and contain median lines; whiskers span the $5$th to $95$th percentiles; and diamonds mark the means.
    }
    \label{fig:recovery_coherence}
\end{figure}

Figure~\ref{fig:recovery_coherence} shows the gain in conditioned squared coherence, after a single non-probe measurement, with states prepared by unitary evolution from unit-filled number-product states. 
We observe that the gain is substantially larger in smaller lattices in both probe-separation cases. 
The gain also depends on the measurement position, with different responses for measurements between and outside the probe sites.

These observations suggest a mechanism that can explain the observed nonmonotonicity observed in the conditioned squared coherence at intermediate measurement rates; see  Figure~\ref{fig:QT_coherence}. 
On the Zeno side of the crossover, because every site is being frequently measured, only a small amount of coherence is developed. 
However, as the measurement rate is decreased into the crossover region, small pockets of the system have undergone sufficient unitary evolution to have become coherent. 
As the measurement rate is decreased further, these pockets grow in size. 
As shown in Fig.~\ref{fig:recovery_coherence}, the gain in coherence is substantially smaller for longer lattices and, since in the steady state $\big[G_{xy}\big]_\mathrm{B}=0$, the coherence itself must also be small. 
This observation is supplemented by the Haar-random benchmark presented in App.~\ref{app: suppression of coherence}, in which we show that a generic ensemble of highly entangled states exhibits low mean-square coherence.  

\subsection{Dynamics in the interaction-dominated regime}

For $J\ll U$, the pattern of on-site number-fluctuation recovery depends not just on the relative strengths of $J$, $U$ and $\lambda$, but also on the occupation configuration. 
We note that even when interactions dominate, there exist resonant hopping processes, described below, that allow fluctuations to develop, despite interactions strongly suppressing other hopping channels. 
For a number-configuration $\ket{\ldots,n_x,n_y,\ldots}$, the moving of one particle from $y$ to $x$ changes the interaction energy by
\begin{equation}\label{eq: recovery hopping detuning}
    \Delta E_{y\to x}=U(n_x-n_y+1)\,,
\end{equation}
with hopping matrix element $-J\sqrt{n_y(n_x+1)}$. 
Generically, the hopping of a boson changes the interaction energy by an amount of order $U$, so such processes are suppressed in this regime. 
In contrast, neighboring occupations that differ by one instead permit a resonant exchange in the appropriate direction, such as $\ket{1,0}\leftrightarrow\ket{0,1}$ or $\ket{2,1}\leftrightarrow\ket{1,2}$. 
The local occupation pattern therefore determines which bonds permit resonant (i.e., unsuppressed) hopping.
When measurements are frequent compared with $\Order(J)$, they interrupt this motion and produce the Zeno suppression described by Eq.~\eqref{eq: Zeno hopping}.
As the measurement rate decreases below the resonant hopping scale, number fluctuations and entanglement can develop within the nearly degenerate Hilbert-space submanifolds of fixed total interaction energy, even while transitions between submanifolds of different total interaction energy are suppressed. 
As a result, number fluctuations can recover on subregions having mobile bosons, while other subregions remain nearly sharp in local number. 
The density and connectivity of mobile regions depend on the occupation patterns generated by the measurement history in concert with the unitary dynamics. 
For near-empty (average) filling, bosons readily hop to neighboring empty sites, and thus local number fuzziness pervades the system.
Near unit filling, resonance promotes the mobility of both holes and doublons in a background of singly occupied sites. 
For high filling, typical occupation numbers are more broadly distributed, so it becomes harder to find resonant modes between neighboring sites (at least when the coordination number remains finite).
Put loosely, one may picture this constrained resonant motion as a multilayer sliding-block puzzle, with the allowed moves determined by neighboring occupations.

To develop a simple estimate of the recovered variance in this setting, consider an isolated resonant pair given by 
$\ket{n+1,n}\leftrightarrow\ket{n,n+1}$. 
This pair has an effective hopping coefficient $(n+1)J$. 
Within this two-state approximation, a number-sharp initial state gives rise to a variance at time $t$ given by 
\begin{equation}\label{eq: resonant pair variance}
    V_x(t)=V_y(t)=\tfrac{1}{4}\sin^2\big[2(n+1)Jt\big]\,.
\end{equation}
Averaging over a coherent oscillation yields a variance of $1/8$ per site, or $1/4$ summed over the pair. 
If $N_\mathrm{p}$ disjoint resonant pairs are present in an $L$-site lattice, their contribution to the spatially averaged on-site quantum variance is approximately $N_\mathrm{p}/(4L)$. 
(Of course, connected mobile regions and off-resonant processes modify this estimate.)\thinspace\ 
This estimate therefore suggests why the quantum variance at weak hopping, shown in Fig.~\ref{fig:QT_variance}a, is nonzero at long times and after many measurements.

\section{Concluding remarks}
\label{sec: Concluding}

In the present work, we have addressed the quantum dynamics of the Bose-Hubbard model while it is being subjected to  measurements of the particle number at random times and lattice sites, focusing on the behavior of the system at long times. 
Using the quantum trajectory method, we have explored the on-site particle number fluctuations, entanglement, and  amplitude of the single-particle coherence, across a range of values of the hopping strength and measurement rate (both measured relative to the interaction strength). 
We have found the following distinct regimes. 
For frequent measurements (i.e., the Zeno regime), entanglement and number fluctuations are both suppressed. 
When the measurements are infrequent, hopping-dominated systems display high entanglement and strong on-site number fluctuations but, despite these features, suppressed single-particle coherence. 
This last feature is in marked contrast with the ground-state behavior of the Bose-Hubbard model in its superfluid phase. 
In the crossover region between these two regimes, where the fall in the entanglement and on-site fluctuations with   increasing  measurement rate is most pronounced, we observe an enhanced magnitude of the single-site coherence.  
The crossover region also features an exchange between the record-conditioned quantum on-site number variance and the trajectory-to-trajectory (Edwards-Anderson) on-site number variance, whereas their sum (i.e., the total on-site number variance) depends only on the record-averaged density matrix, and hence is constant across the parameter space.

To develop a microscopic picture, we have investigated the particle-level dynamics of local number-fluctuation recovery. 
By considering very small (i.e., three-site) subsystems and ``quenches" from number product states of unit filling, we have studied the process of local number-fluctuation recovery. 
This recovery competes with local number measurements, which sharpen occupation numbers on measured sites. 
Furthermore, we have extracted a characteristic on-site number-fluctuation recovery rate.  
In the crossover regime, we found agreement between this rate and the per-site measurement rate. 
This suggests that the origin of the crossover lies in the competition between local number-fluctuation recovery and its interruption by measurements. 
In addition, our study of small subsystems shows that  measurements can enhance the amplitude of the coherence between nearby unmeasured sites.
We find that this enhancement falls with increasing subsystem size. 
This coherence-enhancing ability of measurements explains the increase in coherence observed throughout the crossover region. 
In passing, we note that it would be interesting to ascertain whether the dynamics of small subsystems is adequate for inferring the monitored behavior of macroscopic systems for various lattices and dimensions. 

The Mott side of the (unitary, ground-state) phase diagram (i.e., $J<J_\mathrm{c}$) presents additional intricacies once we turn on measurements that are infrequent, relative to the hopping rates (i.e., $\lambda< J$).
Even when $J\ll U$, there remain resonant hopping channels, which fuel on-site quantum number-fluctuations. 
Therefore, in contrast with the Zeno regime, even in the interaction-dominated regime, on-site quantum number-fluctuations survive, although to a lesser extent than in the hopping-dominated (i.e., $J\gg J_\mathrm{c}$) regime. 
It is plausible that in the interaction-dominated regime the crossover now occurs at a much smaller value of the measurement rate, due to the restriction of the hopping to the resonant channels. 
The nature of the resonant channels is sensitive to the pattern of occupation, and we therefore expect that the statistical mechanics of this regime will be nuanced and thus merits further investigation.
However, in this regime the crossover is harder to establish numerically, owing to the longer time needed to achieve stabilization in simulations for the relevant parameter values.

It remains to be determined whether the observed crossover focused on in the present Paper continues to exist as the system size diverges and, if it does, whether it becomes a sharp dynamical phase transition.
In light of the quench results presented in Ref.~\cite{barmettler2012propagation} and the random quantum circuit results of Ref.~\cite{agrawal2022entanglement}, it is natural to expect that there is indeed a sharp transition between an area-law and a volume-law in entanglement in the large-system limit of the monitored Bose-Hubbard model.
Simulations performed at larger system sizes and MPS bond dimensions~\footnote{or indeed a quantum computer. We note, however, that this approach presents complementary challenges to do with the reading out of the final state.} should be able to capture more accurately the transitional and high-entanglement regimes, and point to where any sharp transitions exist.
On the analytical side, field-theoretic studies of the system in question should able to clarify the universal aspects of the potential transition and provide a story complementary to the microscopic perspective taken here.

\begin{acknowledgments}

We thank Sarang Gopalakrishnan, Jed Pixley, Yicheng Tang, and M.~Gattu for stimulating and insightful conversations. 
This research used computational resources of the SeaWulf high-performance computing cluster at Stony Brook University, made possible by National Science Foundation grants (awards 1531492 and 2215987) and matching funds from the Empire State Development's Division of Science, Technology and Innovation (NYSTAR) program (contract C210148).
This work was performed in part at the Aspen Center for Physics, which is supported by National Science Foundation grants PHY-1607611 and PHY-2210452. 
Generative AI tools were used to assist in simulation code development, literature searches, and editing. 
The authors also benefited from exploratory scientific discussions with these tools during the project.
\end{acknowledgments}

\appendix

\section{Global charge sharpening in the local fuzzy limit}
\label{Appendix: Charge Shapening}

The model studied in this appendix provides a concrete benchmark for deriving charge-sharpening dynamics in the local fuzzy limit, in which local number fluctuations fully recover between measurements.
\citet{bauer2011convergence} established a related state-update framework for a system monitored through repeated measurements of a coupled probe. 
\citet{agrawal2022entanglement} discussed the asymptotic behavior of charge sharpening, using an independent-sampling argument, given in their Sec.~II.C.2. 
Here, we derive an explicit transition law for the charge-sector weights, and analyze the resulting sharpening dynamics under scrambling assumptions discussed later in this appendix.

Charge sharpening in the Zeno regime can be understood as the locking of local occupations at their measured values $o_x\,$.
Neglecting the recovery of local number fluctuations, a site's first measurement fixes its occupation, which remains sharp thereafter.
The total particle number is therefore sharp once every site has been measured.
Let $T^*$ denote the first time by which every site has received at least one measurement.
For independent Poisson measurements at rate $\lambda$ per site, its expectation is
\begin{equation}
    \mathbb{E}[T^*]
    = \lambda^{-1}H_L
    = \lambda^{-1}\sum_{k=1}^L k^{-1}\,,
\end{equation}
where $H_L$ is the $L^\mathrm{th}$ harmonic number.
Thus, this mechanism gives a charge-sharpening timescale of $\Order(\lambda^{-1}\ln L)=
 \Order(\lambda^{-1}d\ln l)$.
Here, $L$ counts the total number of lattice sites, $d$ is the dimension of the lattice, and $l$ is the number of lattice sites along a single dimension.

We now turn to the highly entangled regime. 
Consider a normalized pure state $\ket{\psi_N}$ drawn from the Haar measure on the full fixed-$N$ Hilbert space of an $L$-site system. 
For a fixed site $x$ and occupation outcome $o$, let $q_{N,o}=\langle\psi_N|\Pi_{x,o}|\psi_N\rangle$ denote the Born probability of obtaining $n_x=o$, where $\Pi_{x,o}$ is the corresponding number projector. 
We define $f(N,o,q_{N,o})$ as the probability density of $q_{N,o}$ over the sampled states, with $L$ held fixed and left implicit.
Since the Haar measure is invariant under site permutations, this density is independent of the choice of $x$.

To compute $f(N,o,q)$, let $\Dim_{N,L}$ denote the dimension of the fixed-$N$ Hilbert space. 
The subspace selected by the outcome $n_x=o$ has dimension $\Dim_{N-o,L-1}$, since the remaining $N-o$ particles occupy the other $L-1$ sites. 
For a complex Haar state, the probability weight in a subspace follows a Beta distribution, whose shape parameters are the dimensions of that subspace and its orthogonal complement. 
Thus, for $N>0$ and $0\leq o\leq N$,
\begin{equation}
    q_{N,o}\sim \text{Beta}\left(2\Dim_{N-o,L-1},2\Dim_{N,L}-2\Dim_{N-o,L-1}\right)\,.
\end{equation}

By local scrambling, we mean that, between measurements on the same site, the distribution of local Born probabilities has enough time to relax to the form derived above. 
This requirement is weaker than requiring that the full state become Haar-distributed over the entire fixed-$N$ sector, since only the local occupation statistics are specified. 
For the description of a repeatedly measured process addressed below, we further assume independent sampling of these local probabilities across number sectors and between successive measurements. 
We expect the characteristic timescale for this local scrambling to be related to the number-fluctuation recovery time studied in Sec.~\ref{section: recovery}, which describes how local occupations regain their quantum uncertainty.

A potential concern is that conservation laws during unitary evolution could leave persistent biases in the sampling within each fixed-$N$ sector.
Local number measurements preserve $N$, but their projectors generally do not commute with the Hamiltonian, allowing measurements to redistribute the state's weight amongst different energies.
A simple analogy is furnished by a two-level system with measurement basis $\{\ket{0},\ket{1}\}$ and a Hamiltonian whose rotation axis on the Bloch sphere is tilted, relative to the $z$-axis.
Between rare measurements, the state rotates about this tilted axis, whereas measurements project it back on to either basis state.
The resulting transitions between the $\ket{0}$ and $\ket{1}$ quantum orbits have equal forward and reverse probabilities, so repeated evolution and measurement wash out the initial population bias.
Similarly, for the Bose-Hubbard model with $J\gtrsim U$, we expect measurements to wash out any memory of the initial energy distribution within each number sector on a heuristic timescale $t_{\mathrm{mix}}\sim\nu/\lambda$.
At fixed filling and large $L$, this timescale is much shorter than the total-number sharpening time discussed below, motivating our assumption that persistent intrasector biases can be neglected when describing the charge-sharpening process.

To address the problem of repeated measurements, we now compute the redistribution of sector probability weights due to measurements. 
Consider a locally scrambled pure state that features coherence across several $N$-sectors,
\begin{equation}
    \ket{\psi} = \sum_N e^{i\theta_N}\sqrt{p_N}\ket{\psi_N}\,,
    \qquad p_N\geq0\,,
    \qquad \sum_N p_N=1\,,
\end{equation}
where $\ket{\psi_N}$ is a normalized state in the fixed-$N$ sector and $p_N$ is the probability weight of that sector.
When a local number-measurement results in outcome $o$, the joint probability for each $N$-sector of having outcome probability $q_{N,o}$ is
\begin{equation}
    \dd F(o,\qvec_o) \equiv \prod_N f(N,o,q_{N,o})\dd q_{N,o}\,, 
\end{equation}
where $q_{N,o}=\langle\psi_N|\Pi_{x,o}|\psi_N\rangle$ are the Born probabilities within sector $N$ and $f(N,o,q_{N,o})$ is the probability density of $q_{N,o}$ over the sampled states.
Define the normalized projected state within sector $N$ to be 
$\ket{\psi_{N,o}}=\Pi_{x,o}\ket{\psi_N}/\sqrt{q_{N,o}}$.
The un-normalized state after obtaining outcome $o$ is then
\begin{equation}
    \ket{\psi'_o}_{\text{unnormalized}}
    = \Pi_{x,o}\ket{\psi}
    = \sum_N e^{i\theta_N}\sqrt{p_Nq_{N,o}}\ket{\psi_{N,o}}\,.
\end{equation}
For a given realization $\qvec_o\,$, orthogonality of the number sectors gives the squared norm $Z_o\equiv\sum_Np_Nq_{N,o}\,$, which is the Born probability of outcome $o$.
Averaging over the sampled local probabilities yields the probability of an outcome $o$ conditioned on prior $\pvec$, 
\begin{equation}
    \Pr(o|\pvec)
    = \int Z_o\,\dd F(o,\qvec_o)
    = \sum_N p_N \frac{\Dim_{N-o,L-1}}{\Dim_{N,L}}\,.
\end{equation}
The last equality uses the Beta-distribution mean $\mathbb{E}[q_N]=\Dim_{N-o,L-1}/\Dim_{N,L}$.
An observed outcome $o$ updates the prior weights to $p_N'=p_N\,q_{N,o}/Z_o$.
The joint probability measure of the sampled local probabilities is then
\begin{equation}
    \Pr(\dd\qvec_o\mid\pvec)=\sum_oZ_o\dd F(o,\qvec_o)\,.
\end{equation}
This defines a stochastic transition between normalized sector-weight vectors, with transition kernel
\begin{equation}
    \dd\Kernal(\pvec'|\pvec) = \sum_o\int Z_o\,\delta(\pvec'-\pvec\circ\qvec/Z_o)\,\dd F(o,\qvec_o) \,,
\end{equation}
where $\pvec\circ\qvec$ denotes the element-wise product.

The sector-weight process $\pvec$ is a martingale under the Born-weighted update:
\begin{equation}
    \mathbb{E}[p_N'\mid\pvec]
    = \int p_N'\,\Kernal(\pvec'|\pvec)\,\dd\pvec'
    = p_N\,.
\end{equation}
Thus, the ensemble-averaged sector weights remain unchanged, even as individual measurement records sharpen the distribution.
If the process ultimately sharpens to a single sector, the probability of selecting sector $N$ equals its initial weight.

The same transition can be generated by the following sampling procedure.
Starting from the current sector-weight vector $\pvec$, independently sample a local outcome-probability vector for each sector $N$:
\begin{equation}
    (q_{N,0},q_{N,1},\ldots,q_{N,N})
    \sim \operatorname{Dirichlet}\left(2\Dim_{N,L-1},2\Dim_{N-1,L-1},\ldots,2\Dim_{0,L-1}\right)\,.
\end{equation}
Choose outcome $o$ with probability $Z_o=\sum_Np_N\,q_{N,o}$ and update the sector weights according to
\begin{equation}
    p_N'=\frac{p_N\,q_{N,o}}{\sum_Mp_M\,q_{M,o}}\,.
\end{equation}
We can iterate this construction to obtain the distribution of $\pvec_k$ after $k$ measurements.
At each step $i=1,\ldots,k$, independently sample a fresh Dirichlet vector in each sector, with entries $q_{N,o,i}$.
Conditioned on these draws, the probability of an outcome history $(o_1,\ldots,o_k)$ is
\begin{equation}
    \Pr(o_1,\ldots,o_k\mid\{q_{N,o,i}\})
    = \sum_N p_{N,0}\prod_{i=1}^k q_{N,o_i,i}\,.
\end{equation}
The sector weights associated with this history are
\begin{equation}
    p_{N,k}
    = \frac{p_{N,0}\prod_{i=1}^k q_{N,o_i,i}}
    {\sum_M p_{M,0}\prod_{i=1}^k q_{M,o_i,i}}\,.
\end{equation}
This product representation makes the dependence on the initial weights explicit and provides a direct way to analyze and simulate the evolution of $\pvec$.

In the limit $N,L\to\infty$ with $N/L\to\nu>0$, the Dirichlet distribution concentrates around its mean, $\mathbb{E}[q_{N,o}]=\Dim_{N-o,L-1}/\Dim_{N,L}$.
Approximating each sampled local probability by this mean makes $\pvec$ evolve as a sequence of Bayesian posteriors conditioned on measurement outcomes.
Thus, the charge-sharpening problem reduces to Bayesian inference of the conserved total particle number $N$ from successive local occupation measurements.
In this limit, the conditional probabilities for updates $p_N\to p_N'\propto p_N\,q_{N,o}$ take the form
\begin{equation}
    q_{N,o}
    \simeq \frac{\Dim_{N-o,L-1}}{\Dim_{N,L}}
    \simeq \frac{1}{1+\nu_N}\left(\frac{\nu_N}{1+\nu_N}\right)^o\,,
    \qquad \nu_N\equiv N/L\,.
\end{equation}
This is a geometric series.
The measurement record enters the posterior only through the number of measurements $k$ and the cumulative occupation $s\equiv\sum_{i=1}^k o_i$.
The posterior weights therefore satisfy
\begin{equation}
    p_{N,k}
    \propto p_{N,0}
    \left(\frac{1}{1+\nu_N}\right)^k
    \left(\frac{\nu_N}{1+\nu_N}\right)^s\,.
\end{equation}
Thus, at fixed $k$, the cumulative occupation $s$ is a sufficient statistic for inferring $N$.
This process has the same form as $s$ successes and $k$ failures in Bernoulli sampling with success probability $\nu/(1+\nu)$.

The posterior distribution and variance of $1/(1+\nu)$, conditioned on the record, are
\begin{equation}
    \frac{1}{1+\nu} \sim \text{Beta}(k,s)\,,\quad\quad
    \text{Var}\left[\frac{1}{1+\nu}\right] = \frac{sk}{(s+k)^2(s+k+1)}\,.
\end{equation}
For $s,k\gg1$ with $s/k\to\nu$, the leading posterior variance becomes 
\begin{equation}
    \operatorname{Var}\left[\frac{L}{L+N}\right]
    \approx \frac{\nu}{(1+\nu)^3k}\,.
\end{equation}
Here, $\nu$ denotes the filling around which the posterior concentrates.
To estimate when the total charge becomes sharp, compare the posterior width of $w=L/(L+N)$ with its spacing between adjacent number sectors.
Near the inferred filling $\nu$, this spacing is
\begin{equation}
    \Delta w_N
    = \frac{L}{L+N}-\frac{L}{L+N+1}
    = \frac{L}{(L+N)(L+N+1)}
    \approx \frac{1}{L(1+\nu)^2}\,.
\end{equation}
The criterion $\operatorname{Var}[w\vert\{o_i\}]\lesssim(\Delta w_N)^2$ then gives an estimate of the number of measurements required to resolve adjacent charge sectors,
\begin{equation}
    k_c \sim L^2\nu(1+\nu)\,.
\end{equation}
Since measurements occur at total rate $L\lambda$, the corresponding physical time-scale is given by  $T\sim \nu(1+\nu)L/\lambda=\nu(1+\nu)l^d/\lambda$.
Spatial correlations and the critical dynamics of the sharpening transition are of course beyond the scope of this derivation.

\section{Validation of quantum trajectory simulations}
\label{Appendix: QT validations}

In this appendix we provide additional validation of the quantum trajectory simulations. 
In particular, we focus on the stabilization and lattice-size dependence of the system's diagnostics. 

\begin{figure}[tbp]
    \centering
    \includegraphics[width=\columnwidth]{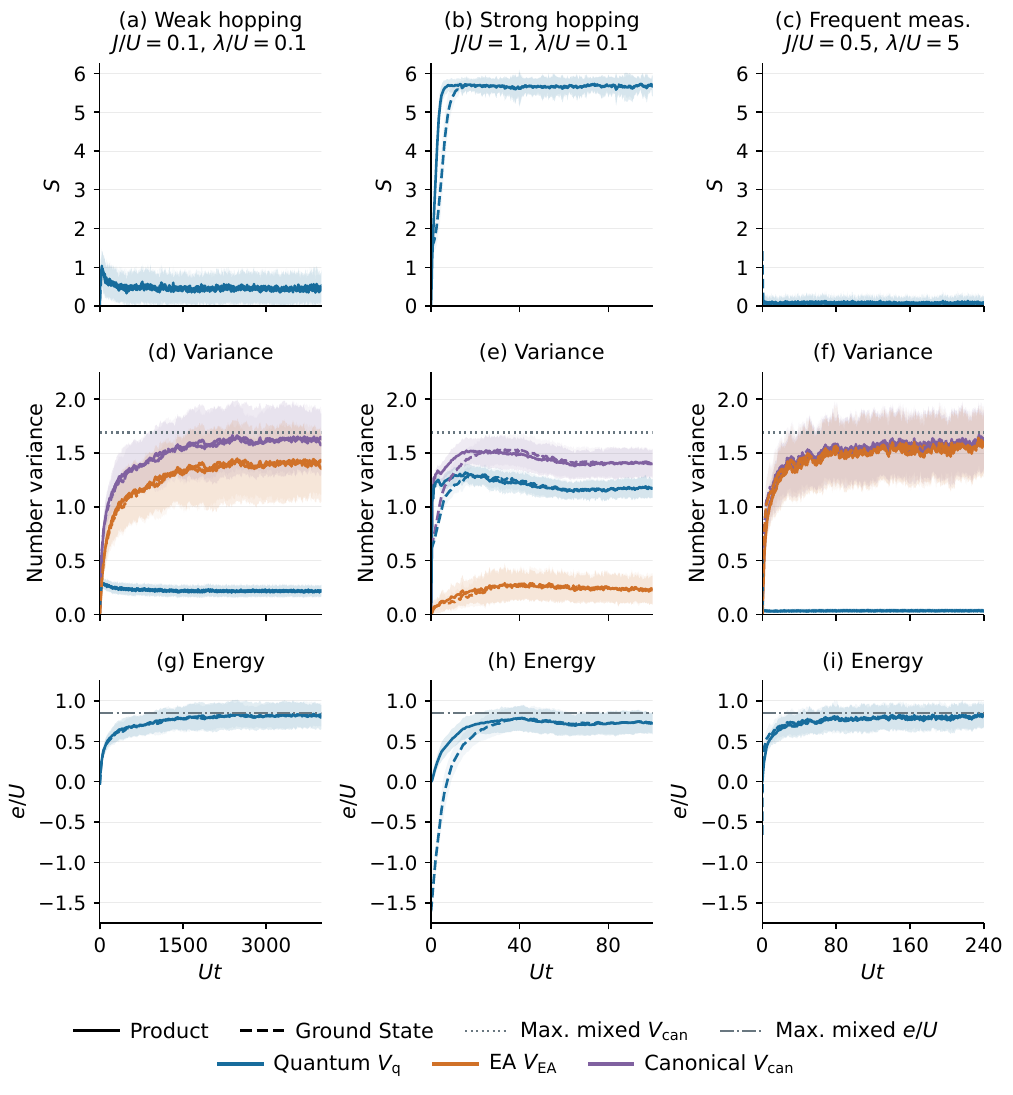}
    \caption{
        Stabilization of the half-chain entropy, on-site quantum number-variance, and (per-site) energy. The columns correspond to $\lambda/U=0.1$, $\lambda/U=1$, and $\lambda/U=10$, respectively. Each panel compares evolution from the ground state and a number product state on a one-dimensional open chain, using the same parameters as in Fig.~\ref{fig:QT_entropy}.
    }
    \label{fig:QT_convergence}
\end{figure}

Figure~\ref{fig:QT_convergence} shows convergence over time of the half-chain entanglement entropy, on-site quantum number variance, and (per-site) energy. For each parameter set, simulations are initialized both in the DMRG ground state and in the number-product state $\ket{1}_1\otimes\ket{1}_2\otimes\dots\otimes\ket{1}_L$.
All three quantities stabilize over time, and the energy per site approaches its theoretical expectation $e_{\text{can}}$ (gray dash-dotted lines) in the sector of fixed total particle number $N$, whereas the gray dotted lines indicate the corresponding theoretical value $V_{\text{can}}\approx 1.69$ of the total on-site number variance for the maximally mixed state in the same sector with the imposed local occupation cutoff.

\begin{figure*}[tbp]
    \centering
    \includegraphics[width=\textwidth]{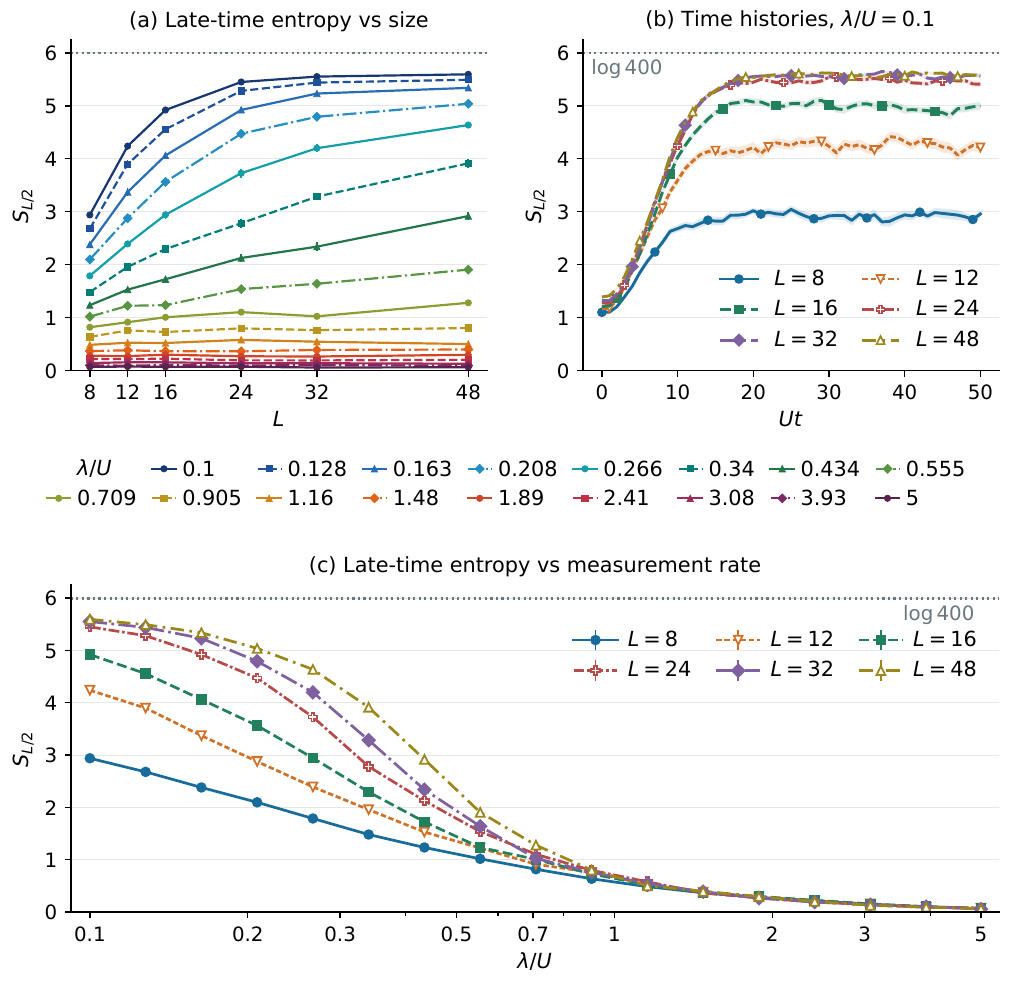}
    \caption{System-size dependence of the half-chain entanglement entropy. Simulations are conducted at unit average filling with $J/U=0.5$, $n_x\leq 3$, and $\chi=400$, for system sizes $L=8,12,16,24,32,48$. 
    The dotted lines mark the entanglement entropy bound $\ln\chi$ imposed by the MPS bond dimension. 
    Panel~(a) shows the late-time entropy as a function of system size at 17 measurement rates. 
    Panel~(b) shows the entanglement entropy dynamics at $\lambda/U=0.1$ for all six system sizes. 
    Panel~(c) shows the late-time entanglement entropy as a function of measurement rate for each system size. 
    Late-time averages are taken over the final $20\%$ of each simulation. 
    Error bars and shaded regions indicate the standard error over 64 quantum trajectories.}
    \label{fig:QT_finite_size_time}
\end{figure*}

Figure~\eqref{fig:QT_finite_size_time} illustrates the system-size dependence of the half-chain entanglement entropy and the limitations imposed by the finite MPS bond dimension. 
At low measurement rates, the entropy exhibits a pronounced increase with system size, consistent with the tendency toward volume-law entanglement. 
However, as shown in panel~(b), at $\lambda/U=0.1$ the late-time entropy approaches the MPS entropy bound $\ln\chi$ for the larger systems, and the entropy curves for $L=32$ and $L=48$ nearly coincide. 
The finite bond-dimension therefore limits our ability to resolve further entanglement growth with system size.

As the measurement rate increases, the system-size dependence of the entropy becomes progressively weaker. 
In the frequent-measurement regime, the entropy curves for different system sizes nearly collapse, consistent with area-law entanglement. 
Although this behavior is suggestive of a measurement-induced entanglement transition, the finite bond dimension, accessible system sizes, and finite simulation times preclude the conclusive determination of the asymptotic scaling behavior.

\section{Trimer model}
\label{Appendix: trimer}
In this appendix, we consider a Bose-Hubbard system of three sites arranged in an open one-dimensional chain, with one center site and two end sites. 
The system is initialized at $t=0$ in the number product state $\ket{\psi_0}=\ket{1,1,1}$, and evolves unitarily under the Bose-Hubbard Hamiltonian in Eq.~\eqref{eq: BH Hamiltonian}.

The initial state has total particle number $N=3$ and is even under reflection about the center site. Number conservation and reflection symmetry therefore restrict the evolution to a six-dimensional subspace, with basis
\begin{equation}
\begin{gathered}
    \ket{\psi_1}=\ket{1,1,1}\,,\quad\quad
    \ket{\psi_2}=\tfrac{1}{\sqrt{2}}\ket{0,1,2}+\tfrac{1}{\sqrt{2}}\ket{2,1,0}\,,\quad\quad
    \ket{\psi_3}=\tfrac{1}{\sqrt{2}}\ket{1,0,2}+\tfrac{1}{\sqrt{2}}\ket{2,0,1}\,,\\
    \ket{\psi_4}=\tfrac{1}{\sqrt{2}}\ket{0,2,1}+\tfrac{1}{\sqrt{2}}\ket{1,2,0}\,,\quad\quad
    \ket{\psi_5}=\tfrac{1}{\sqrt{2}}\ket{0,0,3}+\tfrac{1}{\sqrt{2}}\ket{3,0,0}\,,\quad\quad
    \ket{\psi_6}=\ket{0,3,0}\,.
\end{gathered}
\end{equation}
The Bose-Hubbard Hamiltonian in this basis is
\begin{equation}
    H = \begin{pmatrix}
    0 & 0 & -2J & -2J & 0 & 0 \\
    0 & U & -J & -2J & -\sqrt{3}J & 0 \\
    -2J & -J & U & 0 & 0 & 0 \\
    -2J & -2J & 0 & U & 0 & -\sqrt{6}J \\
    0 & -\sqrt{3}J & 0 & 0 & 3U & 0 \\
    0 & 0 & 0 & -\sqrt{6}J & 0 & 3U
\end{pmatrix}.
\end{equation}
Let $p_i=|\langle\psi_i|\psi(t)\rangle|^2$ denote the probability weight of basis state $\ket{\psi_i}$. In the noninteracting limit $U=0$, these probabilities evolve as
\begin{equation}
\begin{gathered}
    p_1=\tfrac{1}{4}\cos^2\theta(3\cos^2\theta-1)^2\,,\quad\quad
    p_2=\tfrac{9}{4}\cos^2\theta\sin^4\theta\,,\quad\quad
    p_3=2\sin^2\theta\left(\tfrac{3}{4}\sin^2\theta-1\right)^2\,,\\
    p_4=2\sin^2\theta\left(\tfrac{3}{2}\sin^2\theta-1\right)^2\,,\quad\quad
    p_5=\tfrac{3}{8}\sin^6\theta\,,\quad\quad
    p_6=\tfrac{3}{2}\cos^2\theta\sin^4\theta\,,
\end{gathered}
\end{equation}
where $\theta=\sqrt{2}Jt$\,.
For any state in this subspace, the number variance at the center site is
\begin{equation}
    V_\text{center} = p_3+p_4+p_5+4p_6-(-p_3+p_4-p_5+2p_6)^2\,.
\end{equation}

\section{Fluctuation recovery dynamics in larger subsystems}
\label{Fluctuation recovery in the large}
\begin{figure}[tbp]
    \centering
    \includegraphics[width=\columnwidth]{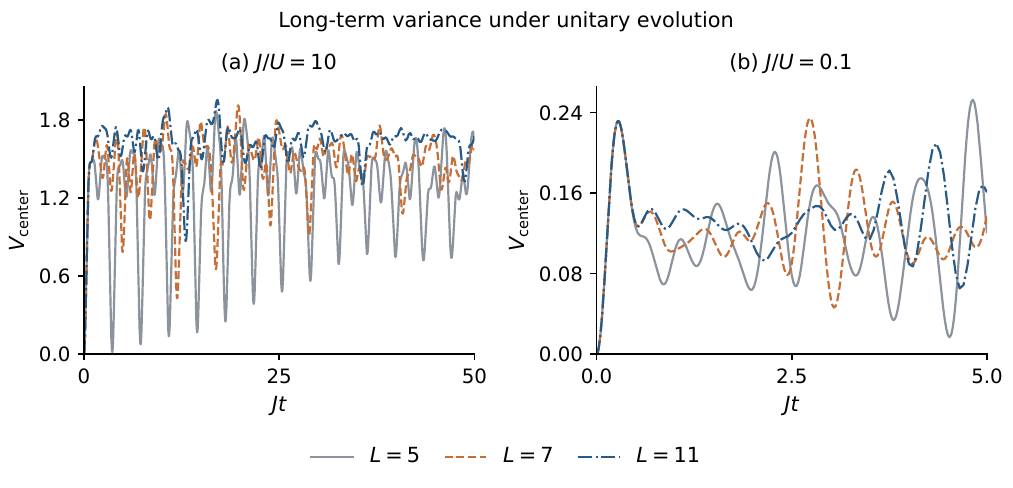}
    \caption{
        Size dependence of variance recovery in isolated open chains, initialized in number-product states of unit filling, for $L=N=5,7,11$. The instantaneous central-site occupation-number variance is shown for (a)~$J/U=10$, $0\leq Jt\leq50$, and (b)~$J/U=0.1$, $0\leq Jt\leq5$.
        Larger, hopping-dominated chains exhibit substantially reduced Floquet behavior, whereas interaction-dominated recovery remains small and oscillatory for all subsystem sizes.
    }
    \label{fig:recovery_late_time}
\end{figure}

In this appendix, we extend the analytical approach of the trimer model, Sec.~\ref{sec: trimer}, to somewhat larger subsystems. We find that the behavior of the late-time recovery also depends on the subsystem size. 
Finite isolated systems generically exhibit coherent oscillations and Floquet behavior, so the instantaneous number-variance can continue to fluctuate around its temporal average. Figure~\ref{fig:recovery_late_time} compares open chains in the hopping-dominated and interaction-dominated regimes. For $J/U=10$, we observe that larger chains have smaller recurrences and a more stable central-site number-variance over the displayed window. For $J/U=0.1$, the variance remains small and oscillatory. The initial recovery is therefore set by local hopping, whereas the later-time behavior also depends on the extent of the system. This suggests that, when measurements interrupt the spreading of correlations after only a few sites become involved, local recovery between measurements can remain strongly oscillatory.

\section{Suppression of coherence in the high-entanglement regime}
\label{app: suppression of coherence}

In this appendix, we provide a benchmark calculation of the record average of the mean square one-body coherence $[|G_{xy}|^2]_\mathrm{B}$ for distinct sites $x$ and $y$, using the Haar-random ensemble, appropriate for the highly-entangled regime laid out in Sec.~\ref{sec: limiting cases}.
This benchmark calculation reveals that $[|G_{xy}|^2]_\mathrm{B}$ falls off exponentially with system size, regardless of the separation of the sites $x$ and $y$.

We start by evaluating the Haar-average of the second moment of density matrix, $\rho_\psi\otimes\rho_\psi$, where $\rho_\psi\equiv\ket{\psi}\bra{\psi}$ denotes the density matrix associated with a pure state sampled from the ensemble.
Its Haar average is given by
\begin{equation}
    \mathbb{E}_\mathrm{Haar}[\rho_\psi\otimes\rho_\psi]
    =\frac{I^{(2)}+S^{(2)}}{\Dim(\Dim+1)}\,,
\end{equation}
where $I^{(2)}$ denotes the identity operator on the two copies of the Hilbert space, $S$ denotes the swap operator (i.e., $S^{(2)}(\ket{a}\otimes\ket{b})=\ket{b}\otimes\ket{a}$), and $\Dim$ denotes the dimension of the Hilbert space.
This result is a consequence of Schur's lemma; see, e.g., \citet{harrow2013church}.
We apply this identity to evaluate the expectation of $|G_{xy}|^2$ in the Haar ensemble: 
\begin{equation}
\begin{aligned}
    \mathbb{E}_\mathrm{Haar}\left[|G_{xy}|^2\right]
    \,&=\mathbb{E}_\mathrm{Haar}\left[\Tr(\rho_\psi b^\dagger_x b^\MphD_y)\Tr(\rho_\psi b^\dagger_y b^\MphD_x)\right]\\
    &=\frac{\Tr(b^\dagger_x b^\MphD_y)\Tr(b^\dagger_y b^\MphD_x)+\Tr(b^\dagger_x b^\MphD_y b^\dagger_y b^\MphD_x)}{\Dim(\Dim+1)}\\
    &=\frac{0+\Tr[n_x(n_y+1)]}{\Dim(\Dim+1)}\\
    &=\frac{\nu+\Tr(\rhobar\,n_xn_y)}{\Dim+1}\,,
\end{aligned}
\end{equation}
where we use the average filling $\nu=N/L$ and maximally mixed state $\rhobar$ to express the result on the last line.
For $\rhobar$ of fixed particle number considered in our Bose-Hubbard system, we have $\Tr(\rhobar\,n_xn_y)=N(N-1)/L(L-1)$ for $x\neq y$. Therefore, $\mathbb{E}_\mathrm{Haar}\left[|G_{xy}|^2\right]$ can be expressed as
\begin{equation}
    \mathbb{E}_\mathrm{Haar}\left[|G_{xy}|^2\right]=\frac{N(N+L)}{L(L+1)(\Dim+1)}\,.
\end{equation}
In the large-number limit, i.e. $(L,N)\to\infty$ with $\nu=N/L$ fixed, we have
\begin{equation}
    \mathbb{E}_\mathrm{Haar}\left[|G_{xy}|^2\right]
    \sim\sqrt{2\pi L}\left[\nu(\nu+1)\right]^{3/2}\left[\frac{\nu^\nu}{(\nu+1)^{\nu+1}}\right]^L\,.
\end{equation}
In other words, the ensemble average of $|G_{xy}|^2$ falls off exponentially with system size $L$.

This suppression of coherence coexists with volume-law entanglement between subsystems for the Haar-random ensemble.
In this scenario, the presence of entanglement is generic for any pair of sites, but these entanglements do not collectively host global coherence of order one.
We believe that this lack of coherence also underlies the small coherence value in the high-entanglement regime of the monitored Bose-Hubbard model.
This behavior marks a clear distinction between the superfluid ground state of the Bose-Hubbard model without measurements, where (quasi) long-range one-body coherence is an essential feature.

\bibliography{refs}

\end{document}